\documentclass[aoas,preprint]{imsart}

\RequirePackage{amsthm,amsmath,amsfonts,amssymb}
\RequirePackage[authoryear]{natbib}
\RequirePackage{graphicx}
\usepackage{bm,booktabs,float,algorithm,algorithmic}
\RequirePackage[colorlinks,citecolor=blue,urlcolor=blue,hyperfootnotes=false]{hyperref}

\startlocaldefs
\renewcommand{\theequation}{\arabic{equation}}
\newtheorem{Lem}{Lemma}
\newtheorem{Th}{Theorem}

\newtheorem{Pro}{Proposition}
\newtheorem{condition}{Condition}

\def\A{{\bf A}}
\def\a{{\bf a}}

\def\f{{\bf f}}

\def\X{{\bf X}}
\def\x{{\bf x}}
\def\Y{{\bf Y}}
\def\y{{\bf y}}

\def\calC{{\cal C}}

\def\calR{{\cal R}}

\def\calD{{\cal D}}

\def\rmE{{\rm E}}

\def\ba{{\boldsymbol\alpha}}

\def\0{{\bf 0}}
\def\1{{\bf 1}}
\def\trans{^{\rm T}}

\def\wh{\widehat}

\def\squarebox#1{\hbox to #1{\hfill\vbox to #1{\vfill}}}

\def\bse{\begin{eqnarray*}}
\def\ese{\end{eqnarray*}}
\def\be{\begin{eqnarray}}
\def\ee{\end{eqnarray}}
\def\bsq{\begin{equation*}}
\def\esq{\end{equation*}}
\def\bq{\begin{equation}}
\def\eq{\end{equation}}

\def\sumIP1{\sum_{i=1, i\in P_1}^N}

\makeatletter
\newcommand*{\ind}{%
\mathbin{%
\mathpalette{\@ind}{}%
}%
}
\newcommand*{\nind}{%
\mathbin{
\mathpalette{\@ind}{\not}
}
}
\newcommand*{\@ind}[2]{
\sbox0{$#1\perp\m@th$}
\sbox2{$#1=$}
\sbox4{$#1\vcenter{}$}
\rlap{\copy0}
\dimen@=\dimexpr\ht2-\ht4-.2pt\relax
\kern\dimen@
{#2}%
\kern\dimen@
\copy0 
}
\makeatother

\graphicspath{{figs/}}
\providecommand{\bseriesno}[1]{#1}
\endlocaldefs

\begin{document}
\begin{frontmatter}
\pdfsubject{Preprint}
\pdfauthor{Huaqing Jin, Yanyuan Ma, Fei Jiang, for the Alzheimer's Disease Neuroimaging Initiative}
\title{Uncertainty-Aware Inference for Brain Volumetric Metrics via Multivariate Conformal Prediction}
\runtitle{Multivariate Conformal Prediction}

\begin{aug}
\author[A]{\fnms{Huaqing}~\snm{Jin}\ead[label=e1]{huaqingjin@mail.tsinghua.edu.cn}}
\author[B]{\fnms{Yanyuan}~\snm{Ma}\ead[label=e2]{yzm63@psu.edu}}
\renewcommand{\and}{\unskip,\space}
\author[C]{\fnms{Fei}~\snm{Jiang}\thanks{\textbf{Corresponding author}}\ead[label=e3]{fei.jiang@ucsf.edu}}
\author{\fnms{for the Alzheimer's Disease Neuroimaging Initiative}\thanks{Data used in preparation of this article were obtained from the Alzheimer's Disease Neuroimaging Initiative (ADNI) database (\url{https://adni.loni.usc.edu}). As such, the investigators within the ADNI contributed to the design and implementation of ADNI and/or provided data but did not participate in analysis or writing of this report. A complete listing of ADNI investigators can be found at: \url{http://adni.loni.usc.edu/wp-content/uploads/how_to_apply/ADNI_Acknowledgement_List.pdf}}}
\address[A]{Department of Statistics and Data Science, Tsinghua University, Beijing 100084, China%
\printead[presep={,\ }]{e1}}

\address[B]{Department of Statistics, Pennsylvania State University, University Park, PA 16802, USA%
\printead[presep={,\ }]{e2}}

\address[C]{Department of Epidemiology and Biostatistics, The University of California, San Francisco, CA 94143, USA%
\printead[presep={,\ }]{e3}}
\end{aug}

\begin{abstract}
Regional brain volumes and metrics derived from them help characterize structural changes in neurological disease. These volumetric metrics are typically estimated from magnetic resonance imaging (MRI). Accelerated MRI shortens scan time by acquiring fewer measurements, but reconstruction errors propagate to the estimated metrics and can compromise clinical decisions based on them.
To account for this uncertainty, we apply multivariate conformal prediction (MCP) to construct a joint prediction set for the volumetric metrics. We further develop a semiparametric extension (SMCP) that exploits the structure of the conformal score to improve estimation of the prediction set radius. At comparable coverage, prediction set size provides a criterion for selecting among reconstruction models. We also propose a hypothesis-testing framework to assess whether the sets retain their nominal coverage in a new population. Together, these components form an end-to-end pipeline that produces a prediction set from an accelerated scan and includes a safeguard for evaluating its applicability to new data.
In simulation studies, both MCP and SMCP achieved coverage close to the nominal level, and their corresponding tests controlled the type I error rate. The SMCP-based test generally had higher power to detect distribution shifts.
In an analysis of data from the Alzheimer's Disease Neuroimaging Initiative, both methods achieved near-nominal empirical coverage, and the proposed tests yielded results consistent with those of a full-sample permutation test in detecting distribution shifts across Braak-associated brain regions.
After accounting for reconstruction uncertainty, we found that abnormal interhemispheric volume asymmetry was more frequent in scans from participants with Alzheimer’s disease than in those from cognitively normal participants, particularly in regions associated with early Braak stages.

\end{abstract}


\end{frontmatter}

\section{Introduction} \label{sec:intro}

\begin{figure}[!t]
  \centering
  \includegraphics[width=0.95\textwidth]{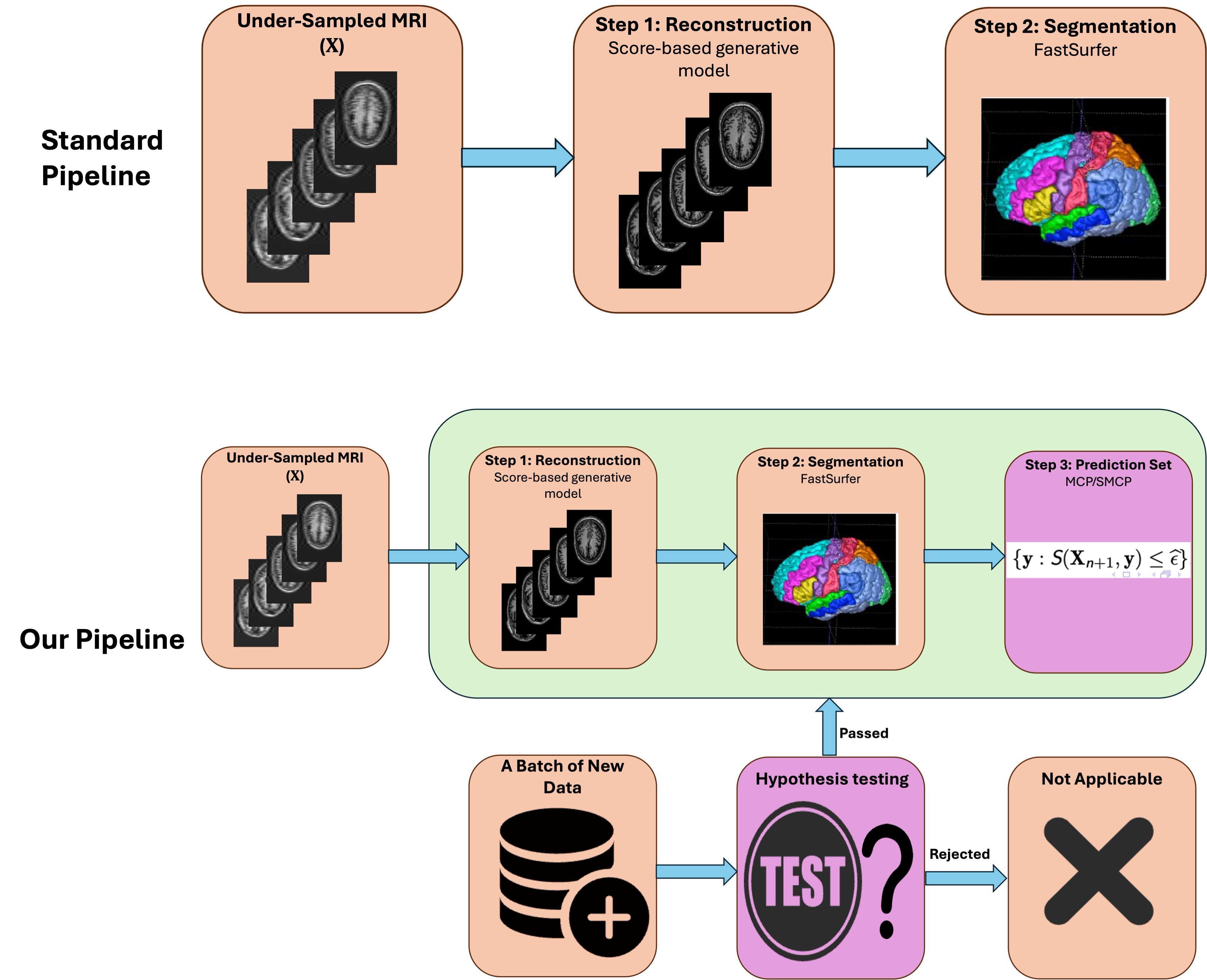}
  \caption{ {\bf Top:} A standard pipeline to estimate the brain volumetric metrics from the under-sampled k-space data.
    {\bf Bottom:} An end-to-end pipeline to construct the prediction set for the brain volumetric metrics from the under-sampled k-space data with a safeguard module to evaluate its applicability to new data.}
  \label{fig:pipeline}
\end{figure}

Brain volumetric metrics, namely the volumes of specific brain regions and quantities derived from them such as inter-hemispheric asymmetries, are standard quantitative markers of brain structure \citep{guadalupe2017human}.
They are central both to understanding normal brain development and aging \citep{bethlehem2022brain}
and to diagnosing neurological disorders and monitoring their progression \citep{giorgio2013clinical}.
In Alzheimer's disease (AD), for example,  one of the most consistent features is brain atrophy, the progressive loss of tissue in characteristic regions, which shows up as reduced regional volumes and altered asymmetries \citep{pini2016brain}.
Similar atrophy patterns are seen in many other neurological and psychiatric disorders \citep{messina2011patterns, zivadinov2001longitudinal}.
Accurate quantification of volumetric metrics relies on high-quality magnetic resonance imaging (MRI) scans, which often require a long acquisition time.
This poses significant challenges for patients with brain
disorders, many of whom may have difficulty remaining still in the
scanner due to cognitive impairment, motor dysfunction, or general
discomfort.
An MRI scanner does not record the image directly but its Fourier coefficients, known as k-space data, and the acquisition time grows with the number of coefficients collected \citep{zbontar2018fastmri}.
Accelerated MRI shortens the scan by collecting only a subset of the k-space data.
As shown in the top panel of Figure~\ref{fig:pipeline}, a standard pipeline for obtaining volumetric metrics from an accelerated scan consists of three steps.
First, a deep learning model reconstructs a full-fidelity image from the under-sampled data \citep{song2022solving, sriram2020end}.
Next, a segmentation algorithm delineates the brain regions in the reconstructed image \citep{henschel2020fastsurfer}.
Finally, the volumetric metrics are computed from the segmented regions.

However, acceleration comes at a cost.
Under-sampling discards information, and the reconstruction model fills the gap with patterns learned from its training images.
Errors in the reconstructed image then propagate through segmentation into the volumetric metrics.
As a result, the metrics from an accelerated scan can differ from those of a fully-sampled scan, and the size of this difference is unknown for any given patient.
In practice, a clinician cannot tell whether an abnormal volume or asymmetry reflects disease or reconstruction error, which may lead to a misleading conclusion.
The point estimate  from the standard pipeline hides this ambiguity, posing a substantial barrier to its clinical use.
It is therefore essential to quantify the uncertainty of the estimated metrics.
Common approaches for deep learning models, such as Monte Carlo dropout \citep{gal2016dropout} and deep ensembles \citep{lakshminarayanan2017simple}, require modifying or retraining the model and offer no guarantee that the true value is covered.
Conformal prediction \citep{papadopoulos2002inductive, vovk2012conditional} overcomes both limitations.
It treats the pipeline as a black box and produces a prediction set that contains the true value with a user-specified probability, assuming only that the scans are exchangeable.

In this work, we bring conformal prediction to the quantification of uncertainty in brain volumetric metrics.
Because these metrics are typically analyzed across several brain regions at once \citep{westman2013regional}, we adopt multivariate conformal prediction (MCP), which constructs a single prediction set for the vector of metrics.
Because MCP only uses the outputs of the pipeline, it can be combined with any existing reconstruction and segmentation models without modification or retraining.

To reduce the variability of the estimation, we further develop a semiparametric MCP (SMCP) method.
For both MCP and SMCP, the prediction sets also provide a practical way to compare reconstruction
models for the volumetric metrics of interest.
 At comparable coverage, a model that yields smaller prediction sets implies higher precision, facilitating a data-driven selection of the most reliable reconstruction framework.
We further show that the prediction sets attain the nominal coverage in finite samples for MCP and asymptotically for SMCP.

Both coverage results assume that new scans are exchangeable with the calibration scans.
In practice, this assumption can be violated by changes in scanner hardware, acquisition protocol, or patient population, and the prediction sets may then fail to reach the nominal coverage.
The sets would then give a false sense of reliability, and clinical decisions based on them could be misled.
To detect such failures, we propose a hypothesis test based on the prediction sets.
Given a small batch of fully-sampled scans from a new population,
the test checks whether our framework still attains the nominal coverage on the new data.
A rejection indicates that the framework should not be applied to the new population without recalibration.
Combining these components, we build an end-to-end pipeline that produces prediction sets for volumetric metrics from under-sampled data, with the hypothesis test serving as a safeguard before the pipeline is applied to a new population (bottom panel of Figure~\ref{fig:pipeline}).
Code for the full pipeline is available at \url{https://github.com/jinTHUlab/imageCP_pipeline}.

The rest of the article is organized as follows.
In Section~\ref{sec:bckg}, we elaborate the application background and the scientific question of our analysis.
We then present the uncertainty quantification methods as well as the hypothesis-testing framework in Section~\ref{sec:method}.
We demonstrate the effectiveness of the pipeline in the real-world scenario by applying it to the Alzheimer's Disease Neuroimaging Initiative (ADNI)  dataset \citep{weiner2025adni} in Section~\ref{sec:real}.
Section~\ref{sec:simu} includes simulation studies to evaluate the performance of the MCP, SMCP and the hypothesis-testing framework.

\section{Application Background and Scientific Question} \label{sec:bckg}

\subsection{Accelerated MRI and the Standard Pipeline} \label{sec:bckg:pipeline}

\begin{figure}
  \centering
  \includegraphics[width=0.95\textwidth]{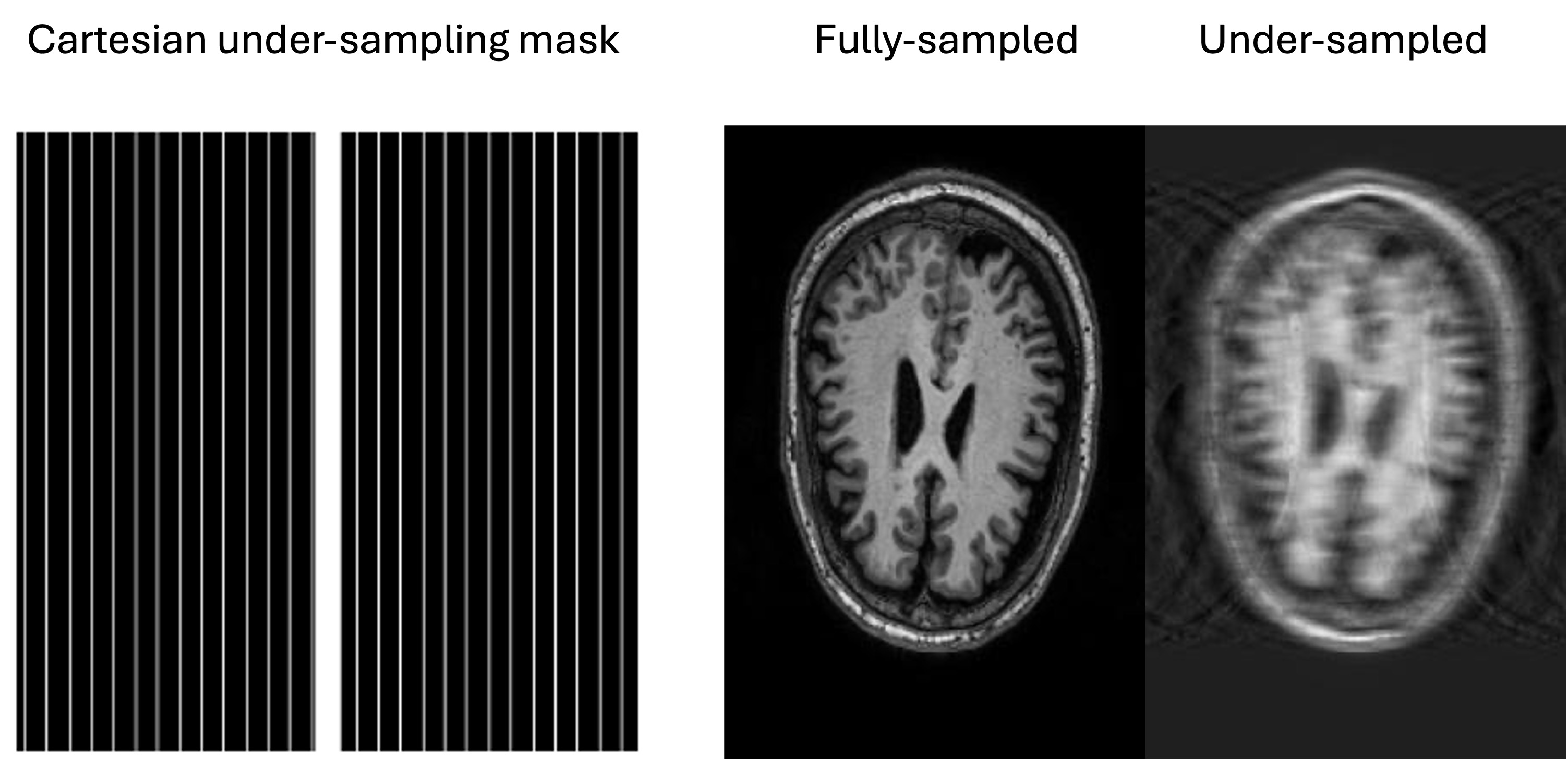}
  \caption{
    {\bf Left:} Cartesian under-sampling mask where the white blocks represent the retained k-space data.
    {\bf Right:} MR images reconstructed from fully-sampled and under-sampled k-space data.
  }
  \label{fig:mask}
\end{figure}

MRI acquisition is an indirect measurement process: the scanner records samples of the Fourier transform of the image, known as k-space data, rather than the image itself \citep{zbontar2018fastmri}.
 The k-space data of a brain MRI scan can be represented as a complex-valued matrix, in which each entry is a Fourier coefficient at a specific spatial frequency.
When all entries are acquired, the image is recovered by the inverse Fourier transform.
Accelerated MRI retains only a subset of the entries according to a predefined sampling scheme, such as a Cartesian, radial, or spiral scheme \citep{han2019k}.
Cartesian under-sampling, which retains only certain columns of the k-space matrix, is the most common scheme in clinical practice \citep{zbontar2018fastmri}.
As Figure~\ref{fig:mask} shows, applying the inverse Fourier transform directly to under-sampled data produces images with aliasing artifacts and blurring.

This is why the standard pipeline (top panel of Figure~\ref{fig:pipeline}) begins with a dedicated reconstruction step, followed by segmentation and metric computation.
The latter two steps are relatively standardized.
FreeSurfer \citep{fischl2012freesurfer} is one of the most widely used tools for brain MRI segmentation.
More recently, FastSurfer \citep{henschel2020fastsurfer} has emerged as a significantly faster alternative, offering comparable performance with substantially reduced computational time.
We adopt FastSurfer throughout this work.
Reconstruction, by contrast, can be performed by many different algorithms and is the main source of variation across pipelines.

We consider two representative reconstruction models that follow different paradigms.
The score-based generative model (Score-GM) \citep{song2022solving} learns a prior distribution of MR images without reference to any acquisition setting and combines it with the observed k-space data at reconstruction stage.
Because it does not assume a fixed sampling scheme, it can adapt to different under-sampling patterns and scanners.
The model we use was trained on the Brain Tumor Segmentation 2021 dataset \citep{menze2014multimodal}.
The end-to-end variational network (E2E-VN) \citep{sriram2020end} is instead trained in a supervised manner for a specific under-sampling scheme.
It performs well when the training and deployment conditions match, but it may generalize poorly when they do not.
The model we use was trained on the fastMRI dataset \citep{zbontar2018fastmri}.
Neither model was trained on the data analyzed in this paper, which mirrors the common practice of applying pretrained models to new data.

\subsection{The ADNI Data and Scientific Questions} \label{sec:bckg:adni}

The Alzheimer's Disease Neuroimaging Initiative (ADNI)
was launched in 2003 as a public--private partnership
to investigate how neuroimaging, biological markers,
and clinical assessments can be combined to characterize
the progression of mild cognitive impairment and
Alzheimer's disease \citep{weiner2025adni}.

Using data downloaded from the ADNI database (\url{https://adni.loni.usc.edu}) between October and December 2024, we curated a dataset comprising $1220$ 3T MRI scans from subjects with AD and $2657$ 3T MRI scans from cognitively normal (CN) subjects, with the two groups balanced in age and sex (Table~\ref{tab:adni-baseline}).
Each scan is a 3D image of size about $256\times256\times160$.
Because ADNI provides only fully-sampled images, we generate the under-sampled k-space data retrospectively.
We apply the fast Fourier transform to each image and then a center-reserved equispaced Cartesian mask with an acceleration factor of $2$.
This mask is a common clinical choice: it keeps the low-frequency coefficients, which carry most of the anatomical structure and contrast, and sub-samples the high-frequency coefficients uniformly.
The volumetric metrics computed from the fully-sampled images serve as the ground truth.

Our analysis focuses on inter-hemispheric asymmetry in brain volume, which has been reported in AD across multiple regions, including the hippocampus, the amygdala, and neocortical regions \citep{derflinger2011grey, wachinger2016whole, thompson2003dynamics}.
Using FastSurfer, we extract left and right hemisphere volumes for the 31 cortical regions defined by the Desikan--Killiany--Tourville  atlas \citep{klein2012101}, as well as for the hippocampus and amygdala.
For each region, the asymmetry metric is the absolute difference between the left and right volumes, normalized by their average to account for differences in head size across subjects.
We group the regions by the Braak staging system \citep{braak1991neuropathological}, which describes the spread of neurofibrillary tangles through the brain in six successive stages in AD.
In our analysis, Braak stages I and II are each represented by a single region per hemisphere.
We therefore group these two regions together, yielding five groups corresponding to Braak stages I--II, III, IV, V, and VI.
For each group, the response $\Y$ is the vector of asymmetry metrics of the corresponding regions.

We use these data for two purposes.
First, we validate the proposed pipeline by comparing the two reconstruction models, evaluating the coverage of the prediction sets, and assessing the hypothesis test for detecting distribution shifts.
Second, we use the validated pipeline to address two scientific questions:
(1) Do AD subjects show abnormal inter-hemispheric asymmetry more often than CN subjects?
(2) How does this difference vary across brain regions associated with different stages of AD pathology, as defined by the Braak staging system?

\section{Quantifying Uncertainty in Brain Volumetric Metric Estimation} \label{sec:method}

\subsection{Quantifying Uncertainty Using Multivariate Conformal Prediction Sets}
\label{sec:mcp}

For the $i$th scan, let $\X_i$ denote the under-sampled k-space data and $\Y_i\in\calR^{d}$ the vector of volumetric metrics computed from the fully-sampled image.
Let $\wh\f(\X_i)$ be the corresponding estimate from the standard pipeline in Section~\ref{sec:bckg:pipeline}, which is treated as fixed.
To quantify the uncertainty of $\wh\f(\X_i)$, we use conformal prediction \citep{papadopoulos2002inductive, vovk2012conditional}, which constructs prediction sets from a fixed predictive model with only exchangeability assumption.
Because $\Y$ contains the metrics of several brain regions, we use its multivariate version (MCP).
Given a calibration set $\calD=\{(\X_i,\Y_i)\}_{i=1}^n$ and a new scan $(\X_{n+1},\Y_{n+1})$, assumed to be independent and identically distributed (i.i.d.), the goal is to construct a prediction set $\calC(\X_{n+1})$ such that
$\Pr\{\Y_{n+1} \in \calC(\X_{n+1})\} \ge 1-\alpha$,
where $1-\alpha$ is the target coverage probability.

Conformal prediction requires a nonconformity score that measures how far an observation deviates from the prediction.
We use the Euclidean norm of the prediction error as the score,
$
S(\X,\Y)=\|\Y-\wh\f(\X)\|_2,
$
which extends the absolute residual commonly used for a scalar response \citep{papadopoulos2002inductive, vovk2012conditional}.
Let $F_S$ be the distribution function of $S(\X,\Y)$ conditional on the fitted pipeline.
 The population radius for MCP is its $(1-\alpha)$-quantile, $\epsilon_S=\inf\{e:F_S(e)\ge 1-\alpha\}$.
Because $\wh\f$ is fixed and not trained on $\calD$, all $n$ scans in $\calD$ can be used for calibration.
We estimate $\epsilon_S$ by $\wh\epsilon_{\rm MCP}$, the $k_n$th smallest of the calibration scores, where $k_n=\lceil(n+1)(1-\alpha)\rceil$. If $k_n>n$, we set $\wh\epsilon_{\rm MCP}=+\infty$.
The prediction set for a new scan is then
$
\calC_{\rm MCP}(\X_{n+1})=\{\y: \|\y-\wh\f(\X_{n+1})\|_2\le\wh\epsilon_{\rm MCP}\},
$
a ball centered at the pipeline's estimate with radius $\wh\epsilon_{\rm MCP}$.

Under exchangeability, $\calC_{\rm MCP}$ attains coverage of at least $1-\alpha$ in finite samples.
 Under the density and sampling conditions of Proposition~\ref{pro:mcp} in the Appendix, $\sqrt n(\wh\epsilon_{\rm MCP}-\epsilon_S)$ has a centered normal limit.
For example, at $1-\alpha=0.9$, $\epsilon_S$ is the 90th percentile of the fitted pipeline's error on the metric vector.
 This gives a common scale for comparing reconstruction models, with a smaller radius indicating a more accurate reconstruction model for the task at hand.

\subsection{Semiparametric Multivariate Conformal Prediction} \label{sec:smcp}

MCP estimates the prediction set radius from an empirical quantile of the scores
$S(\X,\Y)=\|\Y-\wh\f(\X)\|_2$, using only the magnitude of each residual.
The residual vectors also carry directional information. For a given $\X$,
residuals of similar magnitude may be more common in some directions than in
others. Near the boundary of the prediction set, this imbalance determines how
sensitive coverage is to a small change in the prediction center.
We develop a semiparametric MCP (SMCP) method that uses this directional
information through an efficient influence function (EIF) to account for the effect
of estimating the center, with the aim of reducing the variability of the
estimated radius.

For SMCP, we define the target radius using the conditional mean
$\f(\x)=\rmE(\Y\mid\X=\x)$ of the volumetric metrics given the
under-sampled data, i.e., $R=\|\Y-\f(\X)\|_2$.
Let $F_R$ denote the distribution function of $R$,
the SMCP target is the $(1-\alpha)$th quantile of $R$,
$\epsilon_R=\inf\{e:F_R(e)\ge 1-\alpha\}$.
Note that target radius of MCP $\epsilon_S$
uses the fitted pipeline $\wh\f$ as its center, so the two radii coincide
when $\wh\f=\f$.  Under the mild regularity conditions, $\epsilon_R$ satisfies
$F_R(\epsilon_R)=1-\alpha$. Differentiating this quantile equation along
a parametric submodel  \citep{van2000asymptotic} gives the EIF of $\epsilon_R$
 for this family of paths,
\bq \label{eq:eif}
\phi(\x,\y, \epsilon_R)=
-\frac{I\{R \le\epsilon_R\}-(1-\alpha)
+\epsilon_R^{-1}\boldsymbol{\kappa}_{\epsilon_R}(\x)\trans\{\y-\f(\x)\}}
{f_R(\epsilon_R)},
\eq
where $\boldsymbol{\kappa}_\epsilon(\x)=\lim_{b\downarrow0}\frac{1}{2b}\rmE\left[I\{|R-\epsilon|\le b\}\{\Y-\f(\x)\}\mid\X=\x\right]$ and
$f_R(\epsilon_R)$ is the density of $R$ evaluated at $\epsilon_R$.
The detailed derivation is given in Section~\ref{sec:eif-derivation} of the Appendix.
If the center function $\f$ were held fixed, the EIF of $\epsilon_R$ would
consist only of the usual quantile term
$\{(1-\alpha)-I(R\le\epsilon_R)\}/f_R(\epsilon_R)$.
Here, $\f(\x)=\rmE(\Y\mid\X=\x)$ itself changes with the joint distribution
of $(\X,\Y)$. The additional term captures the first-order change in the
quantile due to the resulting shift in the center.

For a candidate radius $e>0$, let $\psi(\x,\y,e)=-\phi(\x,\y,e)f_R(e)$ from \eqref{eq:eif}.
Substituting the fitted pipeline $\wh\f$ and the estimated $\widehat{\boldsymbol{\kappa}}_e(\x)$ gives
$
\widehat\psi(\x,\y,e)
=I\{S(\x,\y)\le e\}-(1-\alpha)
+e^{-1}\widehat{\boldsymbol{\kappa}}_e(\x)\trans\{\y-\wh\f(\x)\}.
$
We estimate $\epsilon_R$ by an approximate root $\wh\epsilon_{\rm SMCP}$ of
\bq \label{eq:smcp-num}
\sum_{i=1}^n\widehat\psi(\X_i,\Y_i,e)=0.
\eq
The prediction set for a new scan is $\calC_{\rm SMCP}(\X_{n+1})=\{\y:S(\X_{n+1},\y)\le\wh\epsilon_{\rm SMCP}\}$.
When $\wh\f$ is sufficiently close to $\f$, $\wh\epsilon_{\rm SMCP}$ is asymptotically normal and $\calC_{\rm SMCP}$ attains the nominal coverage asymptotically as shown in Theorem~\ref{th:smcp} of the Appendix.
In contrast, the finite-sample guarantee of MCP requires no relation between $\wh\f$ and $\f$.

To estimate $\boldsymbol{\kappa}_e(\x)$,
we approximate the limit by setting $b=h$ and replacing $\f$ with the fitted pipeline $\wh\f$.
In practice, we further assume $\boldsymbol{\kappa}_e(\x)$ is common across all $\x$ and
pool residuals across the calibration set.
Specifically, let
$S_j=\|\Y_j-\wh\f(\X_j)\|_2$ and
$K_h(u)=I\{-h<u\le h\}/(2h)$.
Therefore, $\boldsymbol{\kappa}_e(\x)$ is estimated by
$
\wh{\boldsymbol{\kappa}}_e
=
\frac{1}{n}\sum_{j=1}^n
K_h(S_j-e)\{\Y_j-\wh\f(\X_j)\}
$
for all $\x$.
The bandwidth follows the rule of thumb $h=1.06\,a\,\wh\sigma\,n^{-1/5}$, where $\wh\sigma$ is the sample standard deviation of the scores and $a$ is a tuning factor.
We either fix $a$ in advance, which we refer to as SMCP-fixed, or select it from the data, which we refer to as SMCP-adaptive.
For SMCP-adaptive, we draw $100$ bootstrap samples of size $n$ from $\calD$.
Each bootstrap sample is split into two parts of sizes $0.8n$ and $0.2n$: the first is used to compute $\wh\epsilon_{\rm SMCP}$, and the second to compute the empirical coverage of the resulting prediction set.
Among the values of $a$ whose average coverage lies within $[1-\alpha-\eta,\,1-\alpha+\eta]$, with $\eta=0.03$, we choose the one that minimizes the bootstrap variance of $\wh\epsilon_{\rm SMCP}$.

In addition, \eqref{eq:smcp-num} may have multiple roots, and the root
returned by a generic root-finding algorithm \citep{brent2013algorithms} can depend
on the search interval. To guide root selection, we initialize at
$\wh e_0=\wh\epsilon_{\rm MCP}$ as the starting point.
 The MCP radius is a natural initial value
because it gives the calibrated radius before the semiparametric
correction is applied.
To speed up computation, we develop a fixed-point iteration that exploits
the quantile structure of \eqref{eq:smcp-num}.
We write
$
\widehat\psi(\x,\y,e)=I\{S(\x,\y)\le e\}-(1-\alpha)+\wh\psi_1(\x,\y,e),
$
where
$
\wh\psi_1(\x,\y,e)
=e^{-1}\wh{\boldsymbol{\kappa}}_e\trans\{\y-\wh\f(\x)\}
$.
At iteration $k$, we hold the correction term $\wh\psi_1$ fixed at
$\wh e_{k-1}$. This gives a direct update: $\wh e_k$ is the empirical
quantile of the calibration scores at level
$
1-\alpha-n^{-1}\sum_{i=1}^n\wh\psi_1(\X_i,\Y_i,\wh e_{k-1}).
$
Algorithm~\ref{alg:smcp} summarizes the procedure. In all our numerical
studies, the iteration met the stopping criterion within $10$ iterations.

\begin{algorithm}[!t]
  \caption{Fixed-point iteration for solving \eqref{eq:smcp-num}}
  \label{alg:smcp}
  \begin{algorithmic}[1]
    \REQUIRE Calibration set $\calD$; MCP radius $\wh{\epsilon}_{\rm MCP}$;
    maximum number of iterations $K_{\max}$; stopping threshold $\delta$.
    \STATE Set $\wh e_0 \leftarrow \wh\epsilon_{\rm MCP}$.
    \FOR{$k=1$ to $K_{\max}$}
      \STATE Set $\wh e_k$ to the empirical quantile of $\{S(\X_i,\Y_i)\}_{i=1}^n$ at level $1-\alpha-n^{-1}\sum_{i=1}^n \wh\psi_1(\X_i, \Y_i, \wh e_{k-1})$.
      \IF{$|\wh e_k - \wh e_{k-1}| < \delta$}
      \STATE \textbf{break}
      \ENDIF
    \ENDFOR
    \ENSURE $\wh{\epsilon}_{\rm SMCP} = \wh{e}_k$.
  \end{algorithmic}
\end{algorithm}

\subsection{Prevention of Pipeline Misuse on Inappropriate Data Using Conformal Prediction}
\label{sec:hypothesis}

Once the radius has been estimated by MCP or SMCP, the pipeline requires only
under-sampled k-space data from a new scan to construct a prediction set for volumetric metrics.
In practice, however, the pipeline can be applied inappropriately to scans
acquired under a different protocol or obtained from a different patient population.
Such changes may lead to a distributional shift between the calibration set and new data,
so the calibrated radius no longer yields the nominal coverage.
To prevent the misuse, we propose a hypothesis-testing framework to detect the potential data shift.

Consider a batch of $m$ new i.i.d. scans $\{(\X_{n+i},\Y_{n+i})\}_{i=1}^m$ with both under-sampled and fully-sampled data.
Under the null hypothesis that their scores follow the same distribution $F_S$ as the calibration scores,
the proportion of new scans covered by the prediction set should be close to $1-\alpha$  for MCP.
If $\f$ is close to $\wh{\f}$, the proportion should be close to $1-\alpha$ for SMCP as well.
For $j\in\{{\rm MCP},{\rm SMCP}\}$, we therefore use the test statistic
\bsq
T_j=V_j^{-1/2}\,m^{-1/2}\sum_{i=1}^m\left[I\{S(\X_{n+i},\Y_{n+i})\le\wh\epsilon_j\}-(1-\alpha)\right],
\esq
where $V_j$ is the asymptotic variance of the sum.
The variance has two sources: the randomness of the new scans and the estimation error of $\wh\epsilon_j$ from the calibration set.
In Theorem \ref{th:teststat}, we provide the specific form of $V_j$ for MCP and SMCP methods and show that the test statistic $T_j$ goes to the standard normal distribution asymptotically.

\begin{Th} \label{th:teststat}
Suppose that the new scans are i.i.d., independent of the calibration set, and that their scores follow the same distribution as the calibration scores.
Let $n,m\to\infty$ with $m/n\to c\in[0,\infty)$.
\begin{enumerate}
\item[(a)] If the score distribution function $F_S$ is continuous, then $T_{\rm MCP}\overset{d}{\to}N(0,1)$ with
$
V_{\rm MCP}=(1+c)\,\alpha(1-\alpha).
$
\item[(b)] Let $\wh\epsilon_{\rm SMCP}$ be the radius returned by Algorithm~\ref{alg:smcp} after a finite number of updates $K\ge1$.
Assume Conditions~\ref{cond:regularity}--\ref{cond:alignment} in the Appendix.
Then $T_{\rm SMCP}\overset{d}{\to}N(0,1)$ with
  $
V_{\rm SMCP}=\alpha(1-\alpha)+c\,\rmE\{\psi(\X,\Y,\epsilon_R)^2\},
$
where $\psi(\x,\y,\epsilon_R)=-f_R(\epsilon_R)\phi(\x,\y, \epsilon_R)$ by \eqref{eq:eif}.
\end{enumerate}
\end{Th}

The proof is given in Section~\ref{sec:proof-th1} of the Appendix.
Given a significance level $\gamma$, we reject the null hypothesis if $|T_j|$ exceeds the $(1-\gamma/2)$th quantile of the standard normal distribution, and conclude that the pipeline should not be applied to the new population without recalibration.

In practice, we replace $c$ by $m/n$. Using the fitted estimating function in \eqref{eq:smcp-num}, we estimate $\rmE\{\psi(\X,\Y,\epsilon_R)^2\}$ by
$
\frac{1}{n}\sum_{i=1}^n\widehat\psi(\X_i,\Y_i,\wh\epsilon_{\rm SMCP})^2.
$
The simulation studies in Section~\ref{sec:simu} show that the test with these plug-in estimates maintains the nominal size.

The bottom panel of Figure~\ref{fig:pipeline} shows the full pipeline for
constructing prediction sets for brain volumetric metrics from under-sampled
k-space data, including the hypothesis test that helps guard against misuse
in a new population.

\section{Real Data Analysis} \label{sec:real}

\subsection{Data and Analysis Setup}

We illustrate the proposed pipeline (see Figure~\ref{fig:pipeline}) by applying it to a curated dataset from ADNI,
including 2657 MRI scans from CN subjects and 1220 scans from AD subjects.
Note that the FastSurfer segmentation algorithm fails for some MRI scans from raw or reconstructed data.
In all downstream analysis, we only consider the MRI scans whose raw and reconstructed data can be successfully segmented by FastSurfer.
Consequently,
the final analysis includes a cohort of 1911 scans from CN subjects and 823 scans from AD subjects.
The detailed baseline characteristics can be found in Table~\ref{tab:adni-baseline} of the Appendix.

Two reconstruction models, Score-GM and E2E-VN, are compared for our pipeline.
Score-GM, trained on the Brain Tumor Segmentation 2021 dataset \citep{menze2014multimodal},
provides a flexible reconstruction framework by learning the underlying image prior independent of the data acquisition process.
As a result, it does not assume a fixed sampling scheme and can generalize more robustly across different under-sampling configurations or scanner settings.
In contrast, E2E-VN, trained on the fastMRI dataset \citep{zbontar2018fastmri}, follows a supervised paradigm that is typically optimized for a specific under-sampling distribution.
When the under-sampling scheme and acquisition setup are well matched between training and deployment, E2E-VN can achieve strong reconstruction performance.
We aim to evaluate three aspects of our pipeline,
(1) whether the radius of the prediction set can help in selecting a better reconstruction model;
(2) whether the pipeline can produce valid prediction sets; and
(3) whether the hypothesis-testing framework can check the applicability of the pipeline to new MRI scans from other groups.
To this end, we use the asymmetry metrics from $1000$ MRI scans from CN group to estimate radii for the MCP and SMCP methods
and evaluate the pipeline on $200$ CN MRI scans and $200$ AD MRI scans.

The target coverage probability is set to be $1-\alpha=0.9$ and the
significance level for the hypothesis test in potential data shift is set to be $\gamma=0.05$.
The uniform kernel function is used in SMCP methods and the bandwidth factor $a$ for SMCP-adaptive is selected by minimizing the variance of $\wh{\epsilon}_{\rm SMCP}$ in the range of $[1\times 10^{-3}, 1 \times 10^3]$ as described in Section \ref{sec:smcp}.
We repeat the process $1000$ times and report the average results.

\subsection{Reconstruction Model Selection} \label{sec:real:recon}

\begin{figure}[!thbp]
  \centering
  \includegraphics[width=0.95\textwidth]{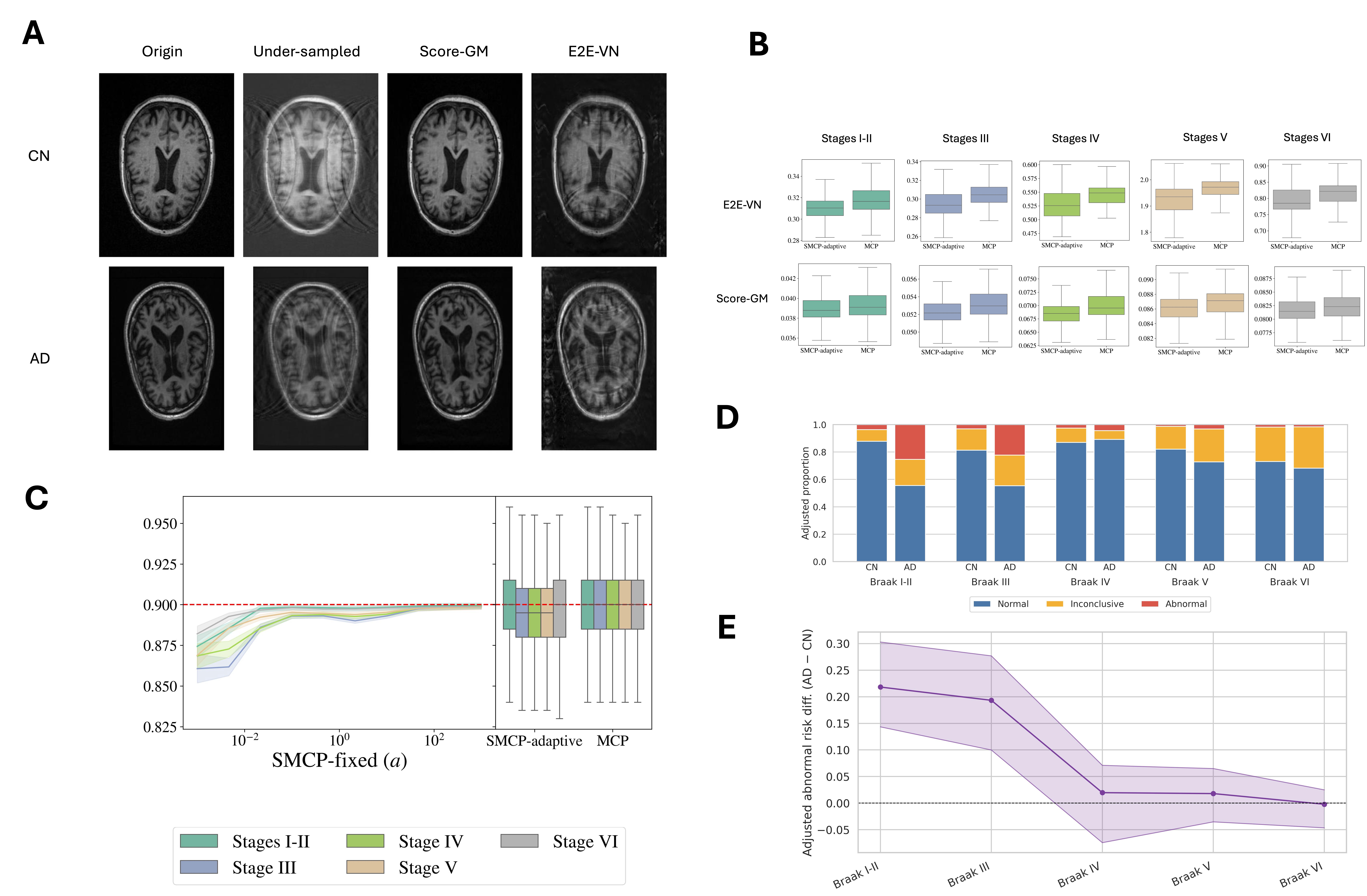}
  \caption{Score-GM: score-based generative model; E2E-VN: end-to-end variational network; CN: cognitively normal.
   {\bf A:} The original, under-sampled and reconstructed (with Score-GM and E2E-VN) MRI slices from two representative MRI scans.
    {\bf B:} The radius ($\wh{\epsilon}_{\rm SMCP}$ or $\wh{\epsilon}_{\rm MCP}$) of the prediction set for the asymmetry metrics under SMCP-adaptive and MCP based on Score-GM and E2E-VN.
    {\bf C:}
    The empirical coverage probability of the prediction set for the asymmetry metrics under SMCP-fixed, SMCP-adaptive and MCP based on Score-GM.
    The x-axis shows the bandwidth factor $a$, which determines the bandwidth $h$ through the relation $h=1.06\,a\,\wh{\sigma}\,n^{-1/5}$.
    {\bf D:} The adjusted proportions of abnormal, inconclusive, normal cases for AD and CN groups across different Braak-associated brain regions.
    {\bf E:} The adjusted proportions difference of abnormal cases and their 95\% confidence intervals between AD and CN groups across different Braak-associated brain regions.}
  \label{fig:ADNI}
\end{figure}

FastSurfer fails for some MRI scans due to their low quality and the failure rates under the two reconstruction models can serve as a naive measure for reconstruction model selection.
For CN group, the failure rate of FastSurfer is $3.73\%$ ($99/2657$ MRI scans) for the Score-GM and $28.08\%$ ($746/2657$ MRI scans) for E2E-VN.
This pattern persists in AD group, where the failure rate is $4.34\%$ ($53/1220$ MRI scans) for the Score-GM and $32.54\%$ ($397/1220$ MRI scans) for E2E-VN.
These results suggest that the Score-GM  is more stable than the E2E-VN in reconstructing under-sampled k-space data.
It is worth noting that the failure rate of FastSurfer for raw MRI scans is $3.99\%$ ($106/2657$ MRI scans) for CN group and $4.51\%$ ($55/1220$ MRI scans) for AD group.
The Score-GM even achieves a lower failure rate than the raw MRI scans.
We further present the reconstructed MRI slices from two representative MRI scans for two reconstruction models in Figure \ref{fig:ADNI} A.
The visual inspection also suggests that the Score-GM produces higher-fidelity reconstructions than E2E-VN.

The preliminary analysis shows the superiority of the Score-GM over E2E-VN.
We then compare the two reconstruction models in terms of the radius ($\wh{\epsilon}_{\rm MCP}$ or $\wh{\epsilon}_{\rm SMCP}$) of the prediction set, which are presented in Figure \ref{fig:ADNI} B (for SMCP-adaptive and MCP) and Figure~\ref{fig:ADNI_supp} in the Appendix (for SMCP-fixed).
Across all Braak stages, Score-GM produces prediction sets with smaller radii than E2E-VN.
This pattern persists for different methods (MCP and SMCP) and different bandwidth factors (fixed and adaptive).
This superior performance is especially pronounced for Stage V, where the radius from E2E-VN is around $20$ times larger than that from Score-GM.
Based on above analysis, the radius ($\wh{\epsilon}_{\rm MCP}$ or $\wh{\epsilon}_{\rm SMCP}$) can serve as a reasonable criterion for reconstruction model selection.
In all following studies, we use the Score-GM for MRI reconstruction in our pipeline.

\subsection{Empirical Coverage and Hypothesis Test}

We next evaluate the empirical coverage of prediction set produced by our pipeline in Figure \ref{fig:pipeline}.
We estimate empirical coverage by averaging over \(1000\) replications.
In each replication, we estimate the radii for MCP and SMCP using $1000$ CN scans and calculate the empirical coverage
on $200$ randomly sampled CN scans.
The results are presented in Figure \ref{fig:ADNI} C,
where we show the empirical coverage probabilities of SMCP-fixed under different bandwidth factors, SMCP-adaptive and MCP.
Overall, the empirical coverage patterns are similar under different Braak stages.
For SMCP-fixed, when the bandwidth factor is extremely small (e.g., $0.01$), the empirical coverage probability is slightly lower than the target level of $0.9$.
After the bandwidth factor $a$ passes a certain threshold $0.1$, the empirical coverage probability increases and reaches the target level of $0.9$.
Both SMCP-adaptive and MCP present satisfactory empirical coverage probabilities, which are close to the target level across all Braak stages.

\begin{table}[!htbp]
  \centering
  \caption{
    The p-values from the permutation test and the size and power from our hypothesis-testing framework for detecting the distribution shift of asymmetry metric residual between the CN and AD groups.
    The permutation test is conducted with $100000$ permutations.
    The size and power are under $1000$ replications with target significance level be $0.05$.
  }
  \label{tab:shift}
  \resizebox{\textwidth}{!}{
  \begin{tabular}{lcccccc}
    \toprule[1.5pt]
    Braak Stage & &  I--II & III & IV & V & VI \\ \midrule[1pt]
    Permutation test & P-value & $< 0.00001$ & 0.00052 & 0.02435 & 0.07011 &  0.01191\\
    MCP & (Size, Power) & (0.038, 0.957) & (0.039, 0.530) & (0.035, 0.064) & (0.035, 0.110) & (0.033, 0.137)\\
    SMCP-adaptive & (Size, Power) & (0.055, 0.975) & (0.061, 0.661) & (0.056, 0.063) & (0.043, 0.135) & (0.042, 0.151)\\
    \bottomrule
  \end{tabular}
  }
\end{table}

We finally evaluate the performance of the hypothesis-testing framework for detecting the distribution shift between the CN and AD groups.
Since we do not have the ground truth, we conduct a permutation test to identify the potential shift at different Braak stages.
Specifically, we perform the permutation test on the asymmetry metric residual $\Y - \wh\f(\X)$ using all available data ($1911$ healthy and $823$ AD MRI scans) with significance level $0.05$.
For each Braak-associated category, we calculate the sample mean and standard deviation of residual vectors for AD and CN groups, respectively and use the $\ell_2$ norm of the difference between the sample mean and standard deviation of healthy and AD data as the test statistic.
We then permute the labels of healthy and AD data and repeat the process $100000$ times to obtain the distribution of the test statistic under the null hypothesis.
Under the null hypothesis, the observed test statistic should not be too large compared to the distribution.
So the p-value is the proportion of the test statistics that are larger than the observed test statistic.
The results are presented in Table \ref{tab:shift}, where we report the p-values for different Braak stages.
To account for multiple comparisons across the five Braak stages, we apply a Bonferroni-corrected significance threshold of $0.01$.
We can see that in Stages I--II and Stage III, the p-values are smaller than $0.01$, indicating that the distribution shift is statistically significant.
In Stage IV, V and VI, the p-values are larger than $0.01$, indicating that the distribution shift is not statistically significant.
We then use our hypothesis-testing framework for the potential data shift.
We perform the hypothesis test for $1000$ replications and report the average results.
The results are presented in Table \ref{tab:shift}, where we report the size and power under both MCP and SMCP-adaptive methods.
Overall, MCP and SMCP-adaptive methods show similar performance while SMCP-adaptive yields a slightly higher power than MCP.
In all Braak stages, the empirical size is controlled around the nominal level of $\gamma=0.05$ for both MCP and SMCP-adaptive methods.
The power is consistent with the permutation test results.
In Stages I--II and Stage III, the power is high for both MCP and SMCP-adaptive methods as permutation test suggests the distribution shift is statistically significant.
In Stages IV, V and VI where the permutation test suggests the distribution shift is not statistically significant, the hypothesis-testing framework shows low power for both MCP and SMCP-adaptive methods.
The high conclusion consistency between the permutation test and the hypothesis-testing framework suggests the validity of our framework in the real-world scenario.
However, our hypothesis-testing framework is more practical.
The permutation test requires a large amount of data from current and new groups, which is not always feasible in practice.  In fact,  if we use only $50\%$ of the total data, the conclusion can be totally different.
However, our hypothesis-testing framework only requires a small amount of data from new group (i.e., $200$ AD MRI scans) to check the applicability of the pipeline to the new group.

\subsection{Brain Region Volume Asymmetry Analysis}
After validating our pipeline on the ADNI dataset,
we apply it to compare brain-region volume asymmetry between healthy and AD groups.
We focus on absolute interhemispheric volume asymmetry within corresponding brain regions,
which is defined as in Section~\ref{sec:bckg}.
In the following analysis, we focus on the SMCP-adaptive method for two reasons.
First, as shown in panels B and C of Figure~\ref{fig:ADNI}, SMCP-adaptive
yields prediction sets with smaller radii than MCP while maintaining coverage
close to the nominal level.
Second, the simulation studies in Section~\ref{sec:simu} show that the hypothesis test
based on SMCP-adaptive had higher empirical power than the MCP test in most settings, particularly under gamma errors.

We randomly select $1000$ MRI scans from healthy controls as reference samples for defining normal asymmetry.
For each Braak-associated category $k$, we calculate the $\ell_2$ norm of the asymmetry metric vector and estimate its conditional 95th percentile, adjusted for age and sex.
This yields an individualized normal threshold, denoted by $\tau_k$.
Note that $\tau_k$ is in fact a function of age and sex and we omit the explicit expression for brevity.
Using the remaining $911$ healthy-control scans and $823$ AD scans, we perform five-fold cross-validation separately within the two groups.
In each split, four folds are used to estimate the radius $\wh{\epsilon}_k$ of SMCP-adaptive, and the resulting prediction set is evaluated on the held-out fold at a target coverage level of $0.9$.

Combining the prediction set with the normal threshold allows us to draw reliable conclusions about brain region volume asymmetry for each MRI scan via explicitly accounting for reconstruction uncertainty.
Let $\Y_{n+1,k}$ denote the asymmetry metric vector for the $k$th Braak-associated category.
We define the underlying asymmetry as abnormal when
$\|\Y_{n+1,k}\|_2>\tau_k$.
The corresponding prediction set is
$\calC_k(\X_{n+1})=\{\y:\|\y-\wh\f_k(\X_{n+1})\|_2\leq\wh{\epsilon}_k\}$.
Whenever $\Y_{n+1,k}\in\calC_k(\X_{n+1})$, the triangle inequality gives
\bsq
\max\!\left\{0,\|\wh\f_k(\X_{n+1})\|_2-\wh{\epsilon}_k\right\}
\leq \|\Y_{n+1,k}\|_2
\leq \|\wh\f_k(\X_{n+1})\|_2+\wh{\epsilon}_k.
\esq
We therefore classify a scan as abnormal if the lower bound exceeds $\tau_k$ and as normal if the upper bound is smaller than this threshold.
All remaining scans, for which neither condition holds, are classified as inconclusive.
Unlike a point estimate alone, this three-way classification distinguishes evidence of abnormality from cases in which reconstruction uncertainty precludes a definitive conclusion.

For each Braak-associated category and diagnostic group, we calculate the proportions of abnormal, normal, and inconclusive scans.
We adjust these proportions for age and sex using multinomial logistic regression
and  the resulting estimates are shown in Figure~\ref{fig:ADNI} D.
We also report the proportion difference of abnormal cases between AD and healthy groups in Figure~\ref{fig:ADNI} E, where the shaded area represents the 95\% confidence interval.
Here the confidence interval is constructed by bootstrap procedure with $1000$ replicates.
Overall, the AD group has a higher proportion of abnormal scans than the healthy group,
which is consistent with previous literature of altered and increased hemispheric structural asymmetry in AD \citep{derflinger2011grey, wachinger2016whole}.

The between-group difference in the proportion of abnormal scans
is most pronounced in regions associated with the earlier Braak stages (I--III) and attenuates in regions associated with the later stages (IV--VI).
A related pattern appears within the AD group: the proportion of abnormal scans generally decreases from early- to late-stage Braak-associated regions.
By contrast, the healthy group exhibits overall stable abnormal proportions across the five Braak-associated categories.

One possible explanation is that the AD cohort is a cross-sectional mixture of individuals with different extents of underlying pathology.
Because Braak-associated regions are affected hierarchically, regions corresponding to earlier stages may be involved in a larger proportion of individuals with AD, including those with more advanced pathology, whereas later-stage regions may be affected primarily in individuals with more widespread disease.
This ordering could explain the decreasing prevalence of abnormal asymmetry across successive Braak-associated categories.
Healthy controls do not exhibit the same AD-specific pathological progression, which may account for their comparatively stable pattern across categories.

These findings demonstrate how the proposed pipeline supports uncertainty-aware comparisons of brain-region volume asymmetry between CN and AD groups, an analysis that the standard point-estimation pipeline alone cannot provide.

\section{Simulation Studies} \label{sec:simu}

We conduct extensive simulation studies to assess the performance of the MCP, SMCP and the hypothesis-testing framework.
We first examine how the estimated MCP and SMCP radii change as the fitted model becomes less accurate,
which can be used to select the most reliable reconstruction model.

We then evaluate whether MCP and SMCP can provide the prediction sets with the desired coverage probability and the power of detecting the distribution shift.
For SMCP-fixed, we set $a=3$ and for SMCP-adaptive, we select the bandwidth factor $a$ by minimizing the variance of $\wh{\epsilon}_{\rm SMCP}$ in the range of $[1\times 10^{-3}, 1\times 10^{3}]$ as illustrated in Section~\ref{sec:smcp}.

The covariate $\X$ is generated from the $100$-dimensional multivariate normal distribution with a mean of $\0$ and an identity covariance matrix.
The response $\Y=[Y_1, \ldots, Y_{d}]^\top$ given $\X$ is generated from the model:
\bq\label{eq:simu}
Y_j = 2\exp\left\{-(\a_j\trans\X)^2\right\} + \epsilon_j,
\eq
where $\A=[\a_1, \ldots, \a_{d}]^\top$ is a $d\times 100$ matrix whose entries are generated from the standard normal distribution
and $\epsilon_j$ is some random error.
We consider three different error distributions for $\epsilon_j$: standard normal distribution, $t(3)$ distribution and gamma distribution with shape parameter $1$ and scale parameter $2$.
Note that all the random errors are standardized to have a mean of $0$ and a variance of $1$.
The dimension of the response $\Y$ is set to be $d=2$ or $10$.
Given a generated dataset with $\A=\A_0$ in \eqref{eq:simu}, the dataset with distribution shift is generated via choosing $\A=0.5\A_0 + 0.5\A_1$, where $\A_1$ is another $d\times 100$ matrix whose entries are generated from the standard normal distribution.
To introduce covariate shift, we increase the marginal standard deviations
of $\X$ from $1$ to $2$ and all pairwise correlations from $0$ to $0.5$.
The test sample size is fixed to be $m=500$ and the calibration sample size varies from $500$ to $16000$.
Denote $\a_{0j}$ as the $j$-th row of $\A_0$ and $\wh f_j(\x)$ as the $j$-th component of $\wh\f(\x)$.
The fitted model is specified as
$
\wh f_j(\x) = 2\exp\left\{-(\a_{0j}\trans\x)^2\right\} + \epsilon'_j,
$
where $\epsilon'_j$ is generated from $N(0, \sigma^2)$.
The parameter $\sigma$ controls the quality of the fit, where a larger $\sigma$ yields a less accurate fitted model.
We vary the value of $\sigma$ from $0.1$ to $3.2$.
The target coverage probability is set to be $0.9$ and the hypothesis test is conducted at the significance level of $0.05$.
All the results are averaged over $1000$ replications.

\begin{figure}[!th]
  \centering
  \includegraphics[width=0.95\textwidth]{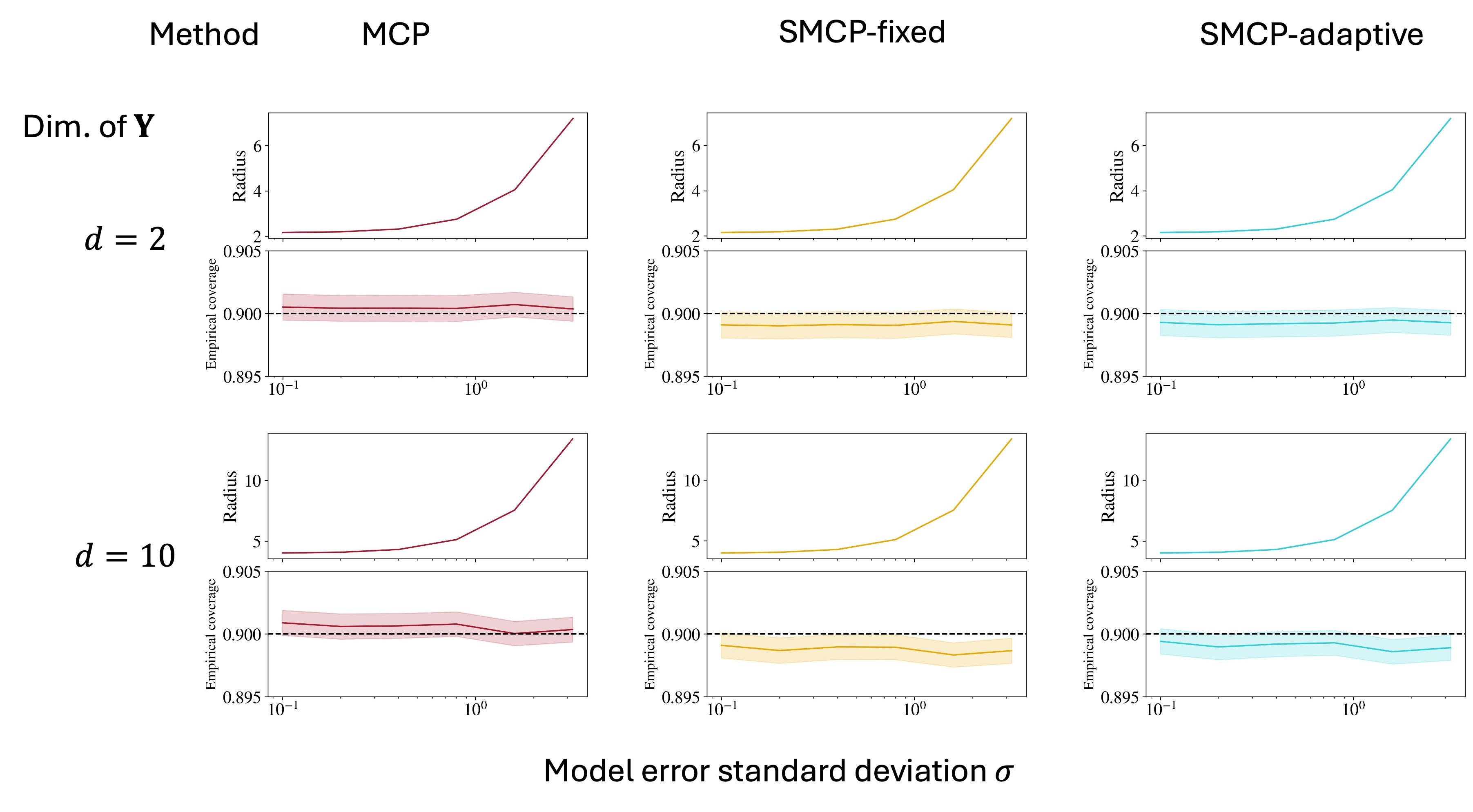}
  \caption{
    The radius and the empirical coverage probability of the prediction set for MCP, SMCP-fixed and SMCP-adaptive methods
    under \textbf{normal} error distribution and different dimensions of the response $\Y$ with calibration sample size $n=1000$.
    The fitted model error standard deviation $\sigma$ varies from $0.1$ to $3.2$.
    The black dashed line represents the target coverage probability.
  }
  \label{fig:simu_eps_normal}
\end{figure}

In Figure \ref{fig:simu_eps_normal}, we present the radius and the empirical coverage probability of the prediction set for MCP, SMCP-fixed and SMCP-adaptive methods under normal error distribution and different dimensions of the response $\Y$ with calibration sample size $n=1000$.
We present the results for other error distributions in Section~\ref{sec:extra-simu} of the Appendix.
The pattern of results is similar for different dimensions of the response $\Y$, different error distributions and different methods.
The empirical coverage probability is robust and close to the target level of $0.9$ with different fitted model error standard deviation $\sigma$
while the radius is increasing with the increase of $\sigma$.
It suggests that the radius is a reliable indicator of the quality of the fitted model, and thus can be used for fitted model selection.

\begin{figure}[!th]
  \centering
  \includegraphics[width=0.95\textwidth]{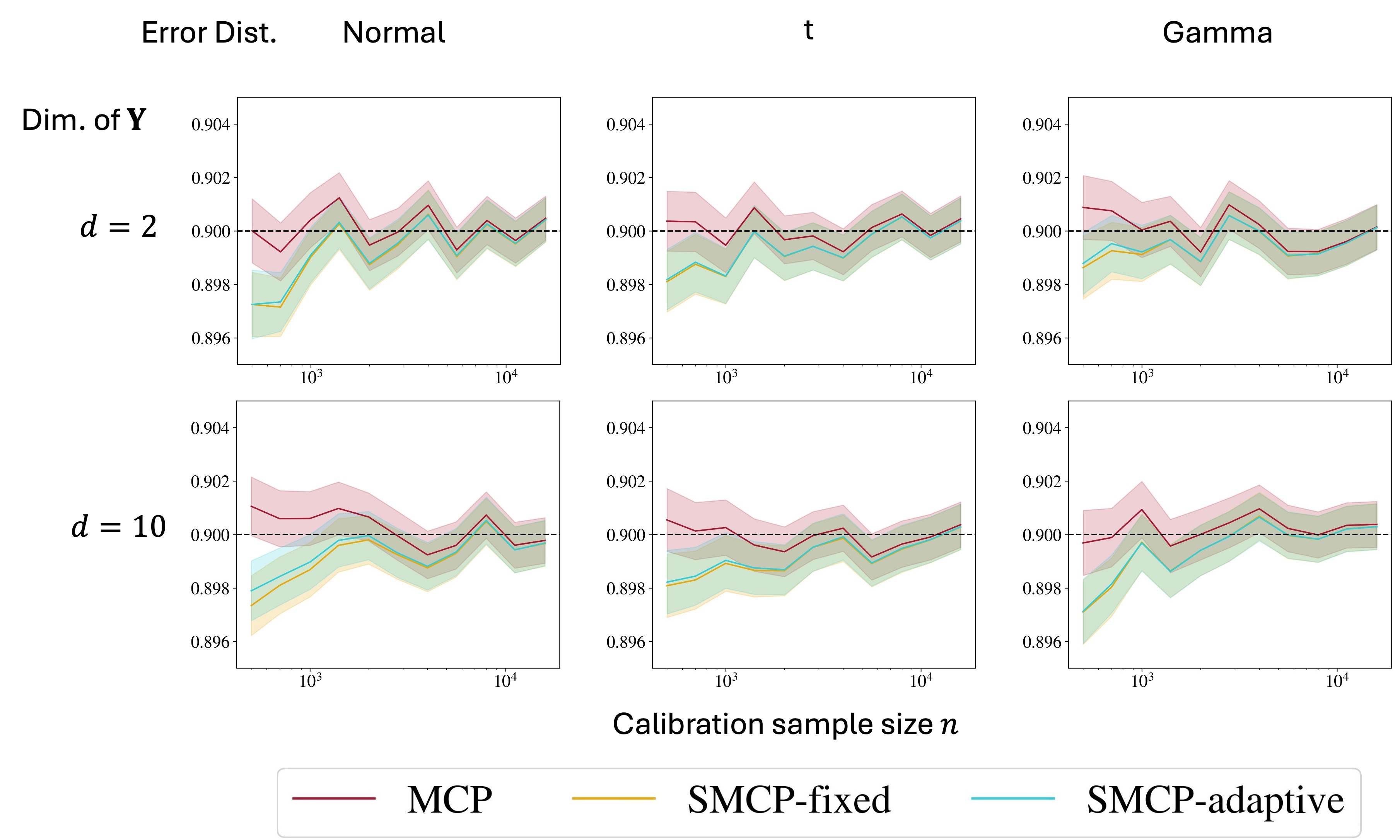}
  \caption{Empirical coverage probability of the prediction set for MCP, SMCP-fixed and SMCP-adaptive methods
  under different error distributions and different dimensions of the response $\Y$ with fitted model error standard deviation $\sigma=0.2$.
  The calibration sample size varies from $500$ to $16000$.
  The shaded area represents the $95\%$ confidence interval of the empirical coverage probability
  and the black dashed line represents the target coverage probability.
  }
  \label{fig:simu_empcv}
\end{figure}

In Figure \ref{fig:simu_empcv}, we present the empirical coverage probability of the prediction set for MCP, SMCP-fixed and SMCP-adaptive methods under different error distributions and different dimensions of the response $\Y$ with fitted model error standard deviation $\sigma=0.2$.
Overall, all methods achieve an empirical coverage probability close to the target level of 0.9 in all scenarios.
The MCP method tends to produce a slightly higher empirical coverage probability than the target level when the sample size is small and $d=2$.
 In contrast, SMCP-fixed and SMCP-adaptive show a slightly lower empirical coverage probability than the target level when the sample size is small and $d=10$.
These minor deviations diminish as the sample size increases.

\begin{figure}[!th]
  \centering
  \includegraphics[width=0.95\textwidth]{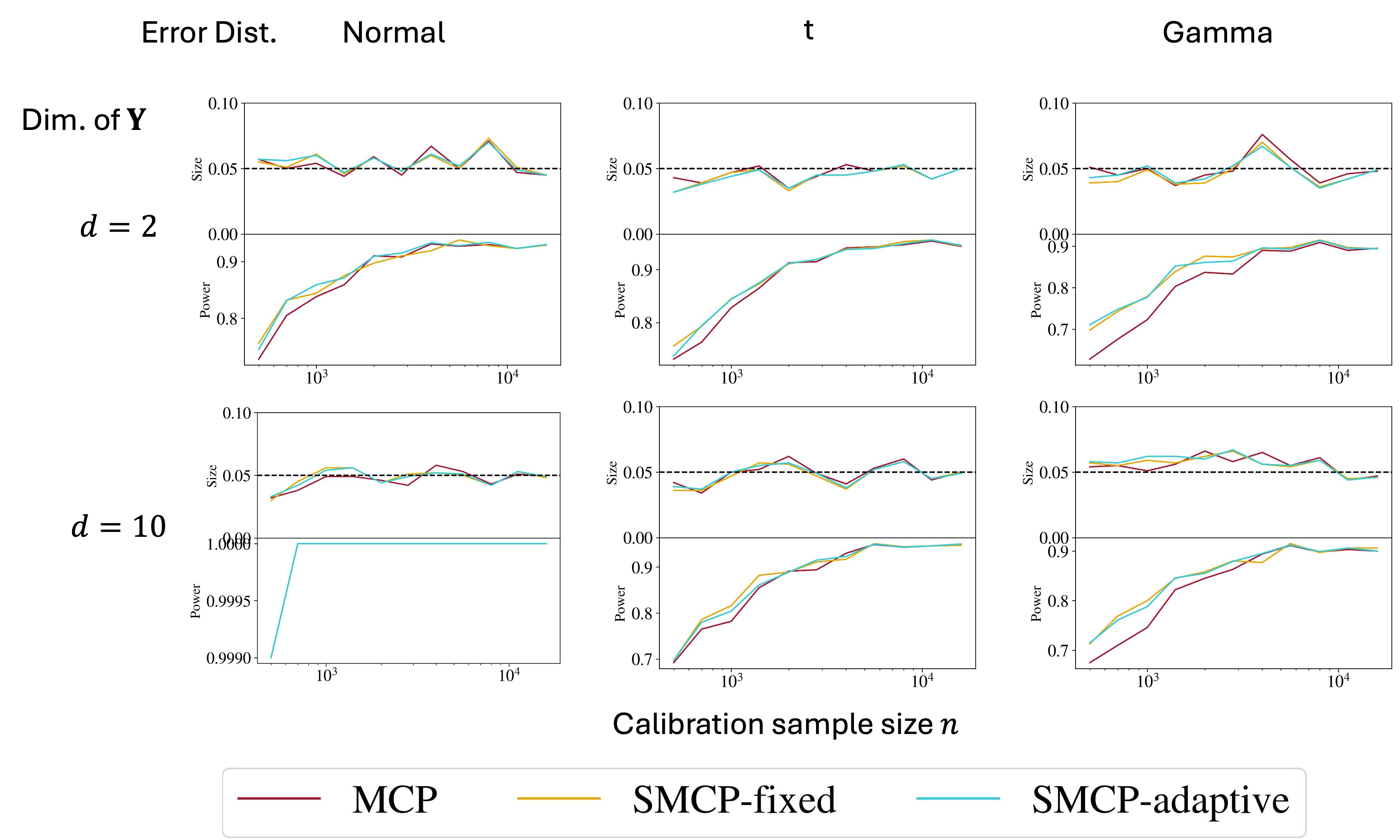}
  \caption{Size and power of our hypothesis-testing framework for MCP, SMCP-fixed and SMCP-adaptive methods
  under different error distributions and different dimensions of the response $\Y$ with fitted model error standard deviation $\sigma=0.2$.
  The calibration sample size varies from $500$ to $16000$.
  The black dashed line represents the nominal size $0.05$.
  }
  \label{fig:simu_size_power}
\end{figure}

We further present the size and power of the hypothesis-testing framework for different methods in Figure \ref{fig:simu_size_power}.
All methods can control the size at the nominal level of $0.05$ for all scenarios even when the sample size is
as small as $500$.
These results indicate that the asymptotic normality of the test statistic in Theorem \mbox{\ref{th:teststat}} is well-behaved even when the sample size is small.
When sample size increases, the power of the hypothesis test increases except for the case of $d=10$ and normal error distribution, where the power is saturated at $1.0$.
When the error distribution is $t(3)$, the MCP and SMCP methods show very similar performance in both size and power.
When the error distribution is gamma distribution, the SMCP-fixed and SMCP-adaptive methods show higher power than the MCP method.
This power gain is more pronounced when the sample size is smaller than $2000$.
Under the normal error distribution, we can also observe some power gain for SMCP methods when the sample size is around $1{,}000$ and $d=2$.

The simulation results verify our intuition that when incorporating the semiparametric modelling into the conformal prediction framework, the variance of estimated critical value $\epsilon$ is reduced, thereby leading to a higher power of the hypothesis test.
However, it is also worth noting that the power gain is less pronounced when the sample size is large or the error distribution is heavy-tailed.
Besides, we can also see that SMCP-fixed and SMCP-adaptive methods show similar performance across all scenarios,
indicating that the bootstrap method to select the bandwidth factor is as good as the manual selection for our simulation setup.

\section{Conclusion}\label{sec:conclusion}

Regional brain volumes and metrics derived from them play an important role in characterizing brain structure and monitoring the progression of neurological disorders.
In practice, a key question is how closely the volumetric metrics estimated from accelerated MRI agree with those obtained from fully sampled MRI and whether these estimates are sufficiently reliable to inform clinical decisions.
 To address this question, we apply MCP to quantify uncertainty in brain volumetric metrics by constructing a joint prediction set for them.
We further propose a semiparametric extension, SMCP, to improve the efficiency of prediction set radius estimation.

Building on MCP and SMCP, we develop an end-to-end pipeline that produces point estimates of brain volumetric metrics and a joint prediction set directly from under-sampled k-space data.
The pipeline can accommodate existing reconstruction and segmentation models without modification or retraining.
Its implementation is available at \url{https://github.com/jinTHUlab/imageCP_pipeline}.
The proposed pipeline has two additional features. First, the size of the prediction set provides a practical criterion for selecting the reconstruction model that yields more precise estimates of the volumetric metrics at comparable coverage.
Second, the pipeline incorporates a hypothesis-testing framework to guard against misuse by assessing whether the calibrated prediction sets retain their nominal coverage in a new population.

Our simulation studies demonstrate that both MCP and SMCP achieve empirical coverage close to the nominal level across a wide range of settings and that the corresponding hypothesis tests control the type I error rate.
 The SMCP-based test generally exhibits higher power to detect distribution shifts, particularly under asymmetric error distributions.
Finally, we apply the proposed pipeline to the ADNI data and demonstrate its effectiveness in reconstruction model selection, uncertainty quantification, and detection of distribution shifts.
After accounting for reconstruction uncertainty and adjusting for age and sex, we find that abnormal interhemispheric volume asymmetry is more prevalent in scans from participants with AD than in those from cognitively normal participants.
This difference is particularly pronounced in brain regions associated with the early Braak stages (I–III).

Several limitations warrant further investigation. First, both MCP and SMCP provide marginal coverage guarantees, which may mask substantial differences in coverage across patient subgroups.
Developing prediction sets that adapt to individual characteristics and image quality could improve the reliability of patient-specific inference.
Second, the proposed pipeline requires fully sampled reference scans for calibration and for assessing its applicability to new populations, which may limit its use in settings where such data are scarce.
Finally, our empirical evaluation relied on retrospectively under-sampled MRI data with a fixed acceleration factor.
Further validation using prospectively acquired data across different scanners, acquisition protocols, and acceleration factors would help establish the generalizability of the proposed pipeline.

\begin{acks}[Acknowledgments]
Data collection and sharing for the Alzheimer's Disease Neuroimaging Initiative (ADNI) is funded by the National Institute on Aging (National Institutes of Health Grant U19 AG024904).
The grantee organization is the Northern California Institute for Research and Education.
In the past, ADNI has also received funding from the National Institute of Biomedical Imaging and Bioengineering, the Canadian Institutes of Health Research, and private sector contributions through the Foundation for the National Institutes of Health (FNIH) including generous contributions from the following: AbbVie, Alzheimer's Association; Alzheimer's Drug Discovery Foundation; Araclon Biotech; BioClinica, Inc.; Biogen; Bristol-Myers Squibb Company; CereSpir, Inc.; Cogstate; Eisai Inc.; Elan Pharmaceuticals, Inc.; Eli Lilly and Company; EuroImmun; F. Hoffmann-La Roche Ltd and its affiliated company Genentech, Inc.; Fujirebio; GE Healthcare; IXICO Ltd.; Janssen Alzheimer Immunotherapy Research \& Development, LLC.; Johnson \& Johnson Pharmaceutical Research \& Development LLC.; Lumosity; Lundbeck; Merck \& Co., Inc.; Meso Scale Diagnostics, LLC.; NeuroRx Research; Neurotrack Technologies; Novartis Pharmaceuticals Corporation; Pfizer Inc.; Piramal Imaging; Servier; Takeda Pharmaceutical Company; and Transition Therapeutics.
\end{acks}
\begin{funding}
Huaqing Jin was supported by start-up funding from Tsinghua University and the Tsinghua University Dushi Program.
\end{funding}

\section*{Code and Data}
Code for the pipeline is available at \url{https://github.com/jinTHUlab/imageCP_pipeline}.
Due to ADNI's restrictions on data redistribution, the MRI data used in our analysis are not included. Researchers must apply for access and download the data directly from ADNI.

\section*{Statement on AI use}
We used Codex (OpenAI) to improve the clarity and readability of the manuscript and to assist with mathematical proofs, code development, and numerical experiments.
The core methodological ideas and the principal components of the code were developed by the authors.
We take full responsibility for the content of the manuscript and the accompanying code.

\clearpage
\pdfbookmark[0]{Appendix}{supplement}
\begin{center}
  \large\bfseries APPENDIX
\end{center}

\setcounter{section}{0}
\setcounter{figure}{0}
\setcounter{table}{0}
\setcounter{Th}{0}
\setcounter{equation}{0}
\renewcommand{\thesection}{S.\arabic{section}}
\renewcommand{\thefigure}{S.\arabic{figure}}
\renewcommand{\thetable}{S.\arabic{table}}
\renewcommand{\theequation}{S.\arabic{equation}}
\renewcommand{\theTh}{S.\arabic{Th}}
\renewcommand{\thePro}{S.\arabic{Pro}}
\renewcommand{\theLem}{S.\arabic{Lem}}
\renewcommand{\thecondition}{C\arabic{condition}}

\renewcommand{\theHsection}{S.\arabic{section}}
\renewcommand{\theHfigure}{S.\arabic{figure}}
\renewcommand{\theHtable}{S.\arabic{table}}
\renewcommand{\theHequation}{S.\arabic{equation}}
\providecommand{\theHTh}{}
\renewcommand{\theHTh}{S.\arabic{Th}}

\newcommand*{\dif}{\mathop{}\!\mathrm{d}}
\providecommand{\bU}{}\renewcommand{\bU}{\mathbf{U}}
\providecommand{\bu}{}\renewcommand{\bu}{\mathbf{u}}
\providecommand{\bv}{}\renewcommand{\bv}{\mathbf{v}}
\providecommand{\bh}{}\renewcommand{\bh}{\mathbf{h}}
\providecommand{\ba}{}\renewcommand{\ba}{\mathbf{a}}
\providecommand{\bkappa}{}\renewcommand{\bkappa}{\boldsymbol{\kappa}}
\providecommand{\calN}{}\renewcommand{\calN}{\mathcal{N}}
\providecommand{\calF}{}\renewcommand{\calF}{\mathcal{F}}
\providecommand{\bbP}{}\renewcommand{\bbP}{\mathbb{P}}
\providecommand{\bbG}{}\renewcommand{\bbG}{\mathbb{G}}
\providecommand{\convd}{}\renewcommand{\convd}{\overset{d}{\longrightarrow}}
\providecommand{\convp}{}\renewcommand{\convp}{\overset{p}{\longrightarrow}}

\allowdisplaybreaks

\section{Additional Simulation Results}\label{sec:extra-simu}

\begin{figure}[!ht]
  \centering
  \includegraphics[width=0.95\textwidth]{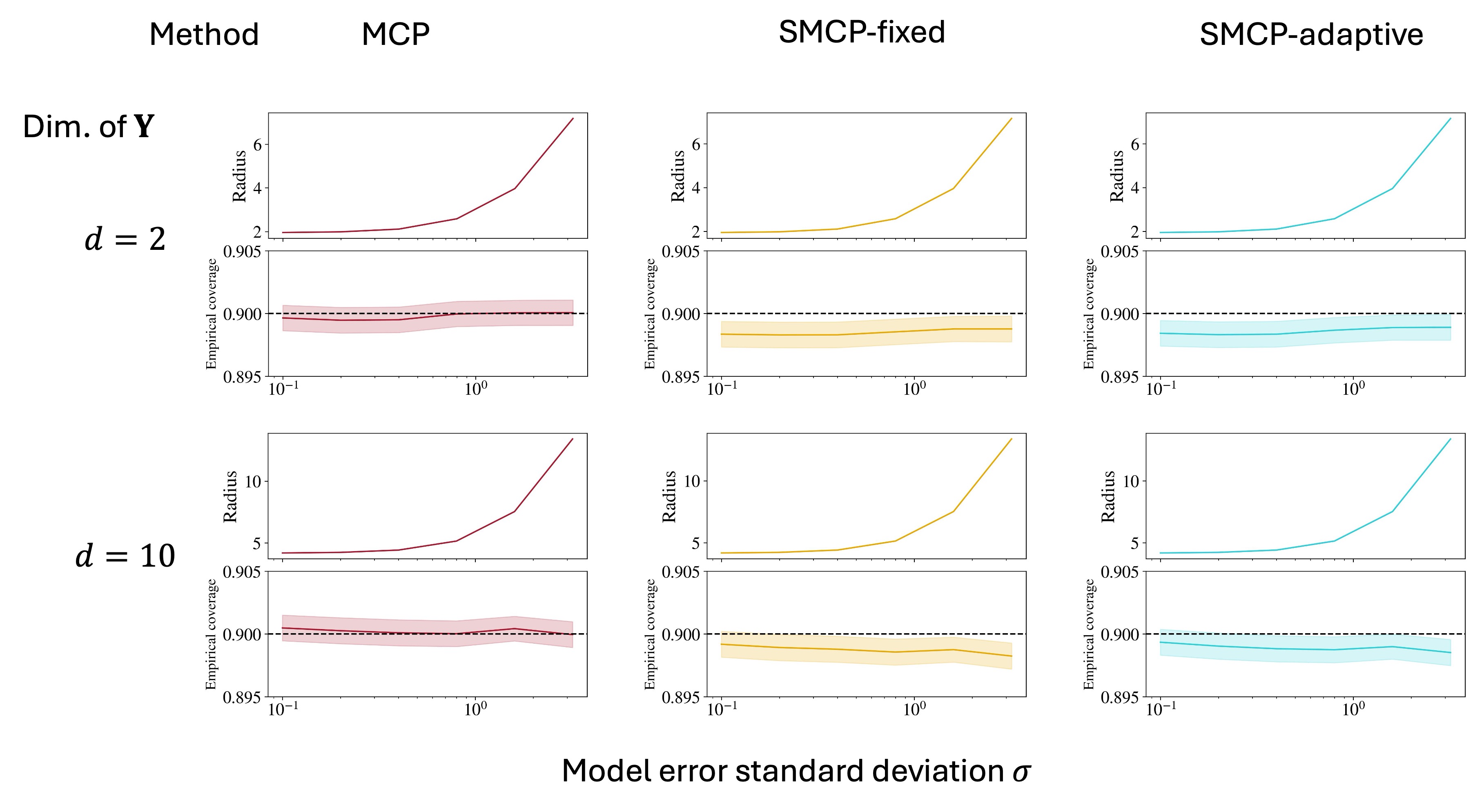}
  \includegraphics[width=0.95\textwidth]{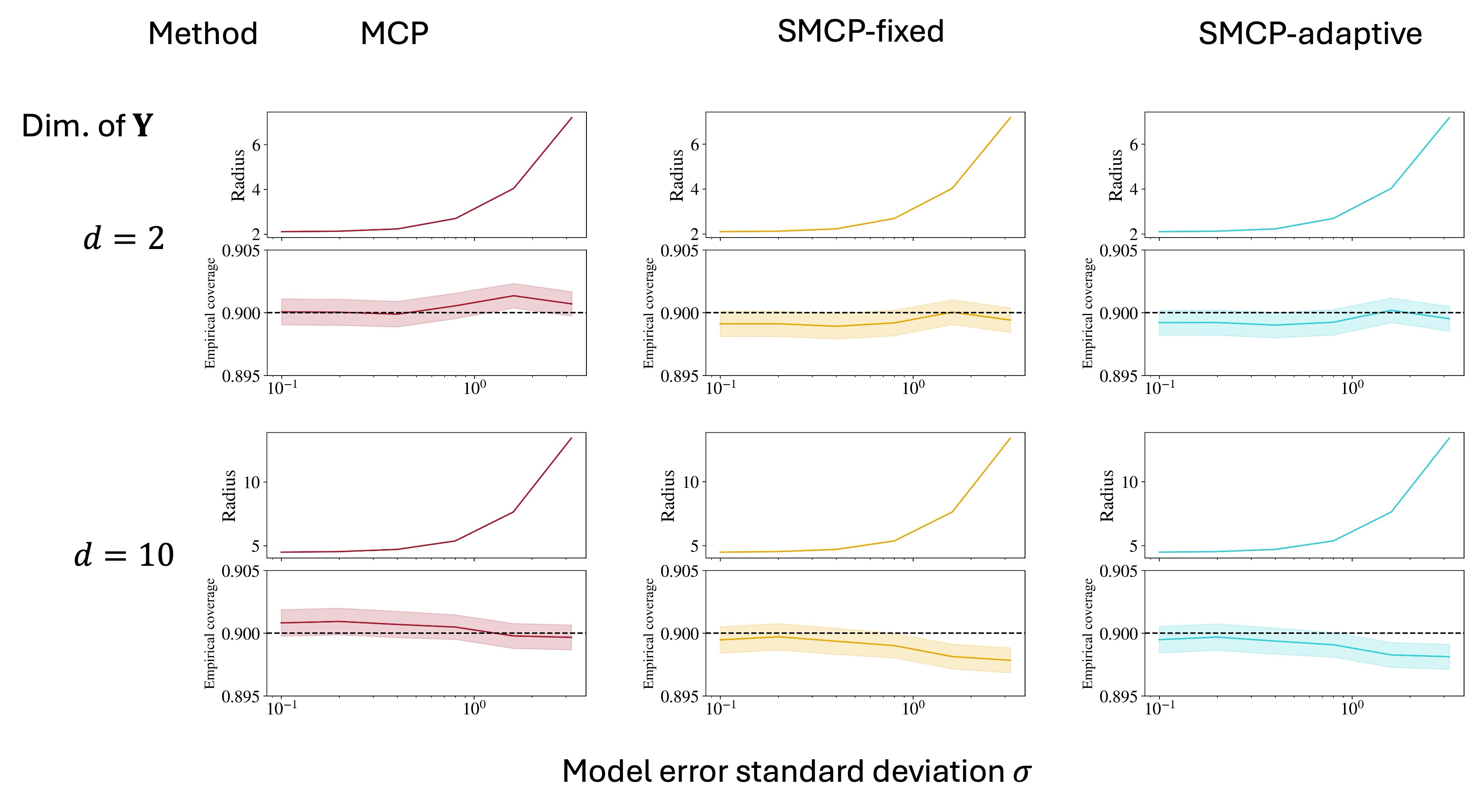}
  \caption{
    The radius and the empirical coverage probability of the prediction set for MCP, SMCP-fixed and SMCP-adaptive methods
    under \textbf{t} (top) and \textbf{gamma} (bottom) error distributions and different dimensions of the response $\Y$ with calibration sample size $n=1000$.
    The fitted model error standard deviation $\sigma$ varies from $0.1$ to $3.2$.
    The black dashed line represents the target coverage probability.
  }
  \label{fig:simu_eps_others}
\end{figure}

In the manuscript, we present the radius and the empirical coverage probability of the prediction
set for MCP, SMCP-fixed and SMCP-adaptive methods under normal error distribution in Figure~\ref{fig:simu_eps_normal}.
Here, we present the results for t and gamma error distributions in Figure~\ref{fig:simu_eps_others}.
As we can see, the results pattern is similar for different error distributions.

\clearpage

\section{More Details on the Real Data Analysis}\label{sec:extra-adni}

\begin{figure}[!htbp]
  \centering
  \includegraphics[width=0.95\textwidth]{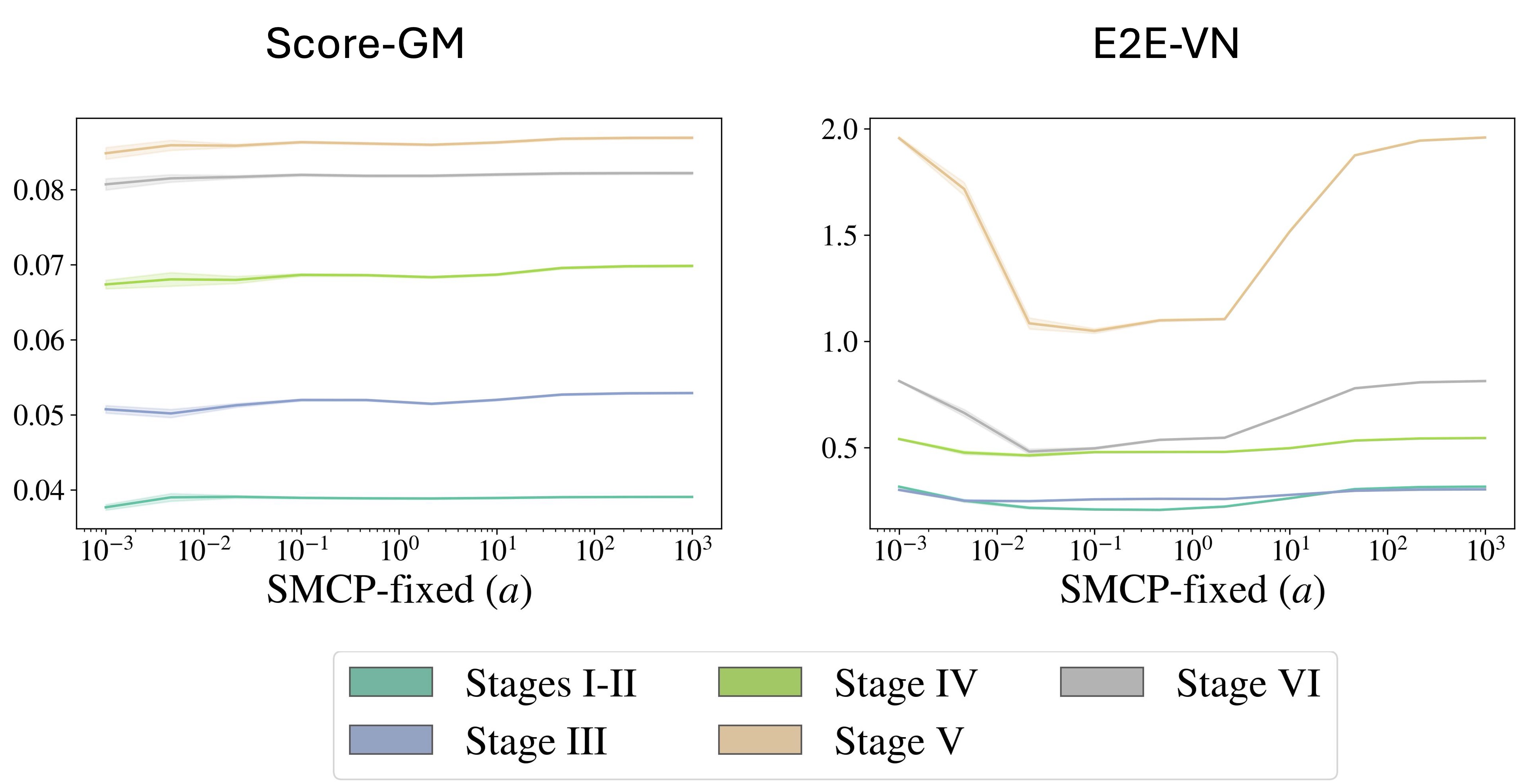}
  \caption{
    The radius $\wh{\epsilon}_{\rm SMCP}$ of the prediction set for the asymmetry metrics under SMCP-fixed based on Score-GM and E2E-VN.
    Score-GM: score-based generative model; E2E-VN: end-to-end variational network; CN: cognitively normal.
  }
  \label{fig:ADNI_supp}
\end{figure}

The baseline characteristics of all curated ADNI 3T MRI scans and the scans retained for the final analysis are shown in Table~\ref{tab:adni-baseline}.
In Figure~\ref{fig:ADNI_supp}, we present the radius $\wh{\epsilon}_{\rm SMCP}$ of the prediction set for the asymmetry metrics under SMCP-fixed based on Score-GM and E2E-VN.

\begin{table}[!htbp]
  \centering
  \caption{
    Baseline characteristics of all curated ADNI 3T MRI scans and the scans retained for the final analysis.
    Age is reported as mean (SD) and sex as $n$ (\%).
  }
  \label{tab:adni-baseline}
  \resizebox{\textwidth}{!}{
  \begin{tabular}{lcccc}
    \toprule[1.5pt]
    & \multicolumn{2}{c}{All curated 3T MRI scans}
    & \multicolumn{2}{c}{Final analysis scans} \\
    \cmidrule(lr){2-3} \cmidrule(lr){4-5}
    Characteristic & CN & AD & CN & AD \\ \midrule[1pt]
    MRI scans, $n$
      & 2,657 & 1,220 & 1,911 & 823 \\
    Age (in years), mean (SD)
      & 75.63 (6.25) & 75.62 (7.74)
      & 75.40 (6.39) & 75.37 (7.79) \\
    Female, $n$ (\%)
      & 1,409 (53.0\%) & 647 (53.0\%)
      & 996 (52.1\%) & 365 (44.3\%) \\
    \bottomrule
  \end{tabular}
  }
\end{table}

\section{Theoretical Results and Proofs}
\label{sec:theory}

\subsection{Notation and Regularity Conditions}
\label{sec:notation}

Throughout, $q=1-\alpha\in(0,1)$, $Z=(\X,\Y)$ has distribution $P$, and
$\|\cdot\|$ denotes the Euclidean norm (written $\|\cdot\|_2$ in the main
text).  For a possibly vector-valued function $g$ of $Z$, write
$Pg=\rmE\{g(Z)\}$ and $\|g\|_{P,2}=\{P(\|g\|^2)\}^{1/2}$.  The calibration
observations $Z_i=(\X_i,\Y_i)$, $i=1,\ldots,n$, are i.i.d.\ copies of $Z$.
The pipeline $\wh\f$ is trained on external data that are independent of
the calibration and future observations.  All probability statements are
conditional on $\wh\f$, which is therefore treated as a fixed function; in
the asymptotic statements for SMCP, $\wh\f$ is allowed to change with $n$,
for example through the size of the external training sample.

\par\medskip\noindent\textit{Two scores and two targets.}
Both prediction sets are built from the nonconformity score
$S(\x,\y)=\|\y-\wh\f(\x)\|$.  Let $F_S$ and $f_S$ be the distribution
function and, when it exists, the density of $S(\X,\Y)$, and let
$\epsilon_S=\inf\{e:F_S(e)\ge q\}$ be its $q$-quantile.  The semiparametric
calculation is instead based on the conditional mean
$\f(\x)=\rmE(\Y\mid\X=\x)$, the oracle residual $\bU=\Y-\f(\X)$, and
\[
R=\|\bU\|,
\]
with distribution function $F_R$, density $f_R$ and $q$-quantile
$\epsilon_R=\inf\{e:F_R(e)\ge q\}$. MCP estimates $\epsilon_S$
(Proposition~\ref{pro:mcp}) and SMCP estimates $\epsilon_R$
(Theorem~\ref{th:smcp}). The two radii coincide when $\wh\f=\f$.

\par\medskip\noindent\textit{Boundary moment.}
For $e>0$, define the population boundary moment by the same window limit as in the main text,
\begin{equation}\label{eq:boundary-moment}
\bkappa_e(\x)=\lim_{b\downarrow0}\frac{1}{2b}\,
\rmE\!\left[I\{|R-e|\le b\}\bU\mid\X=\x\right].
\end{equation}
The fitted boundary moment uses the uniform kernel $K_h(u)=I\{-h<u\le h\}/(2h)$ evaluated at $u=S-e$.

\par\medskip\noindent\textit{Estimating function and EIF.}
For $z=(\x,\y)$, let $\psi(z,e)$ and $\widehat\psi(z,e)$ denote the population and fitted estimating functions, respectively. Then
\begin{align}
 \psi(z,e)&=I\{\|\y-\f(\x)\|\le e\}-q
       +e^{-1}\bkappa_e(\x)\trans\{\y-\f(\x)\}, \label{eq:psi}\\
 \widehat\psi(z,e)&=I\{S(\x,\y)\le e\}-q+\psi_1(z,e), \nonumber\\
 \psi_1(z,e)&=e^{-1}\wh\bkappa_e(\x)\trans\{\y-\wh\f(\x)\}. \nonumber
\end{align}
For the paths in Proposition~\ref{pro:eif}, the efficient influence
function at the target radius is
\begin{equation}\label{eq:app-eif}
 \phi(z)=-\psi(z,\epsilon_R)/f_R(\epsilon_R).
\end{equation}

\begin{condition}\label{cond:regularity}
\begin{enumerate}
\item[(i)] $\rmE\|\Y\|^2<\infty$.
\item[(ii)] For almost every $\x$, the conditional distribution of $\bU$
given $\X=\x$ has a Lebesgue density $p(\bu\mid\x)$ satisfying
$|p(\bu\mid\x)-p(\bv\mid\x)|\le L_0\|\bu-\bv\|$ for all $\bu,\bv$,
with a common finite constant $L_0$.
\item[(iii)] $f_R(\epsilon_R)>0$.
\end{enumerate}
\end{condition}

Write $B_e=\{\bu:\|\bu\|\le e\}$ and let $\sigma_e$ be surface measure
on $\partial B_e$ (counting measure on $\{-e,e\}$ when $d=1$).
By (ii), $p(\bu\mid\x)\le M=1/\mathrm{vol}(B_1)+L_0$ uniformly, since
its integral over the unit ball centered at $\bu$ is at most one.
Thus $R$ has no atoms and polar coordinates give its density at $e>0$,
\[
 f_R(e)=e^{d-1}\rmE\!\int_{\partial B_1}p(e\bv\mid\X)\,\sigma_1(\dif\bv).
\]
This density is continuous by dominated convergence. Since $0<q<1$,
$\epsilon_R>0$ and $F_R(\epsilon_R)=q$. By (iii) we may choose
$\rho>0$ so that $f_R$ is bounded above and away from zero on
$\calN=[\epsilon_R-\rho,\epsilon_R+\rho]\subset(0,\infty)$.

\begin{Lem}\label{lem:shift}
Assume Condition~\ref{cond:regularity}.  For $\bh\in\calR^{d}$ and
$e>0$, let
\[
G(\x,\bh,e)=\Pr(\|\bU-\bh\|\le e\mid\X=\x).
\]
Then, for almost every $\x$ and every $e\in\calN$, the map
$\bh\mapsto G(\x,\bh,e)$ is continuously differentiable with
\begin{equation}\label{eq:gradient}
\nabla_{\bh}G(\x,\mathbf 0,e)=e^{-1}\bkappa_e(\x),
\qquad
\bkappa_e(\x)=\int_{\|\bu\|=e}\bu\,p(\bu\mid\x)\,\sigma_e(\dif\bu),
\end{equation}
and, for all $\bh\in\calR^{d}$,
\begin{equation}\label{eq:taylor}
\left|G(\x,\bh,e)-G(\x,\mathbf 0,e)-e^{-1}\bkappa_e(\x)\trans\bh\right|
\le\frac{L}{2}\|\bh\|^2,
\end{equation}
with $L=L_0\sigma_{\epsilon_R+\rho}(\partial B_{\epsilon_R+\rho})$.
Moreover, $\bkappa_e(\x)/e$ is uniformly bounded on $\calN$ and,
for some $L_1<\infty$ and all $s,t\in\calN$,
$\sup_{\x}\|\bkappa_s(\x)/s-\bkappa_t(\x)/t\|\le L_1|s-t|$,
where the supremum over $\x$ is essential.
\end{Lem}

\begin{proof}
Fix $\x$ satisfying (ii). A change of variables gives
$G(\x,\bh,e)=\int_{B_e}p(\bh+\bu\mid\x)\dif\bu$. Its gradient is
\[
\nabla_{\bh}G(\x,\bh,e)
=e^{d-1}\int_{\partial B_1}\bv\,p(\bh+e\bv\mid\x)\,\sigma_1(\dif\bv).
\]
For a smooth density this follows by differentiating the ball integral
and applying the divergence theorem. Smoothing $p(\cdot\mid\x)$ by
convolution gives smooth densities converging uniformly to $p$ by (ii).
Their ball integrals and the displayed gradients therefore converge
uniformly in $\bh$, which proves the formula for $p$.
For $0<b<e$, polar coordinates express the window average in \eqref{eq:boundary-moment} as
\[
\frac{1}{2b}\int_{e-b}^{e+b}\!\left\{\int_{\partial B_s}\bu\,p(\bu\mid\x)\,\sigma_s(\dif\bu)\right\}\dif s.
\]
The inner integral is continuous in $s$ at $e$ by (ii). Its value at $e$ is therefore $\bkappa_e(\x)$.
Substituting $\bh=\mathbf 0$ in the gradient formula gives \eqref{eq:gradient}.
The gradient is $L$-Lipschitz in $\bh$ by (ii), so integration along
the segment from $\mathbf 0$ to $\bh$ gives \eqref{eq:taylor}.
At $\bh=\mathbf 0$ the gradient is uniformly bounded because $p\le M$.
It is uniformly Lipschitz in $e\in\calN$ because $e^{d-1}$ and
$p(e\bv\mid\x)$ are bounded and Lipschitz there for $\|\bv\|=1$.
This proves the last assertion.
\end{proof}

By (i), $\rmE\|\bU\|^2\le\rmE\|\Y\|^2<\infty$. The uniform boundary
bound in Lemma~\ref{lem:shift} then gives
$\rmE\{\psi(Z,\epsilon_R)^2\}<\infty$.

\subsection{MCP: Finite-Sample Coverage and Asymptotic Normality}
\label{sec:mcp-proof}

Let $S_i=S(\X_i,\Y_i)$ for $i=1,\ldots,n+1$, and let
$k_n=\lceil(n+1)q\rceil$.  The empirical quantile of order $q(1+n^{-1})$
used by MCP is $\wh\epsilon_{\rm MCP}=S_{(k_n)}$, the $k_n$th smallest of
the calibration scores $S_1,\ldots,S_n$, when $k_n\le n$, and
$\wh\epsilon_{\rm MCP}=+\infty$ otherwise.

\begin{Pro}\label{pro:mcp}
\begin{enumerate}
\item[(i)] If $S_1,\ldots,S_{n+1}$ are exchangeable, then
\[
\Pr\{\Y_{n+1}\in\calC_{\rm MCP}(\X_{n+1})\}
=\Pr\{S_{n+1}\le\wh\epsilon_{\rm MCP}\}\ge q.
\]
If, in addition, the scores are almost surely distinct, this probability
is at most $q+(n+1)^{-1}$.
\item[(ii)] Suppose that $\wh\f$ does not change with $n$, that
$S_1,\ldots,S_n$ are i.i.d., and that $F_S$ is differentiable at
$\epsilon_S$ with derivative $f_S(\epsilon_S)>0$.  Then, as $n\to\infty$,
\[
\sqrt n(\wh\epsilon_{\rm MCP}-\epsilon_S)\convd
\mathrm N\left(0,\frac{\alpha(1-\alpha)}{f_S(\epsilon_S)^2}\right).
\]
\end{enumerate}
\end{Pro}

\begin{proof}
(i) The first equality is the definition of $\calC_{\rm MCP}$.  If
$k_n>n$ the set is the whole space and the claim is trivial, so let
$k_n\le n$, and let $S_{(k:n+1)}$ be the $k$th smallest of all $n+1$
scores.  First,
\begin{equation}\label{eq:rank-equiv}
S_{n+1}\le S_{(k_n)}\quad\Longleftrightarrow\quad
S_{n+1}\le S_{(k_n:n+1)}.
\end{equation}
Indeed, if $S_{n+1}\le S_{(k_n)}$, then at most $k_n-1$ of
$S_1,\ldots,S_n$, and hence of all $n+1$ scores, are strictly smaller than
$S_{n+1}$, so $S_{(k_n:n+1)}\ge S_{n+1}$.  Conversely, if
$S_{n+1}>S_{(k_n)}$, then at least $k_n$ of $S_1,\ldots,S_n$ are strictly
smaller than $S_{n+1}$, so $S_{(k_n:n+1)}<S_{n+1}$.  Second, let
$N=\#\{j\le n+1:S_j\le S_{(k_n:n+1)}\}$, so that $N\ge k_n$, with equality
when the scores are distinct.  Because $S_{(k_n:n+1)}$ is a symmetric
function of the scores, exchangeability implies that
$\Pr\{S_j\le S_{(k_n:n+1)}\}$ does not depend on $j$.  Therefore, by
\eqref{eq:rank-equiv},
\[
\Pr\{S_{n+1}\le\wh\epsilon_{\rm MCP}\}
=\frac{\rmE(N)}{n+1}\ge\frac{k_n}{n+1}\ge q.
\]
When the scores are almost surely distinct, the first inequality is an
equality and $k_n/(n+1)<q+(n+1)^{-1}$.  The upper bound is trivial when
$k_n>n$, because then $q+(n+1)^{-1}>1$.

(ii) Fix $x\in\calR$, and let $p_n=F_S(\epsilon_S+x/\sqrt n)$ and
$N_n=\sum_{i=1}^nI\{S_i\le\epsilon_S+x/\sqrt n\}$, so that
$N_n\sim\mathrm{Binomial}(n,p_n)$.  For all large $n$ we have $k_n\le n$
and
\[
\left\{\sqrt n(\wh\epsilon_{\rm MCP}-\epsilon_S)\le x\right\}
=\left\{S_{(k_n)}\le\epsilon_S+x/\sqrt n\right\}
=\{N_n\ge k_n\}.
\]
Differentiability of $F_S$ at $\epsilon_S$ implies continuity there, so
$F_S(\epsilon_S)=q$ and
$p_n=q+f_S(\epsilon_S)x/\sqrt n+o(n^{-1/2})$.  Moreover
$k_n=nq+O(1)$.  Consequently,
\[
a_n\equiv\frac{k_n-np_n}{\{np_n(1-p_n)\}^{1/2}}
\longrightarrow-\frac{f_S(\epsilon_S)\,x}{\{q(1-q)\}^{1/2}}.
\]
By the Lindeberg--Feller central limit theorem,
$T_n\equiv(N_n-np_n)/\{np_n(1-p_n)\}^{1/2}\convd\mathrm N(0,1)$, and this
convergence is uniform in the argument of the distribution function
because the limit is continuous.  Hence, with $\Phi$ the standard normal
distribution function,
\[
\Pr\left\{\sqrt n(\wh\epsilon_{\rm MCP}-\epsilon_S)\le x\right\}
=\Pr(T_n\ge a_n)\longrightarrow
\Phi\left(\frac{f_S(\epsilon_S)\,x}{\{q(1-q)\}^{1/2}}\right),
\]
which is the distribution function of
$\mathrm N\{0,q(1-q)/f_S(\epsilon_S)^2\}$ at $x$.  The claim follows
because $q(1-q)=\alpha(1-\alpha)$.
\end{proof}

The argument in part (ii) only uses $k_n=nq+o(n^{1/2})$, so the inflation
of the quantile level from $q$ to $q(1+n^{-1})$ does not change the limit,
which is the classical one for the empirical $q$-quantile
\citep[Corollary~21.5]{van2000asymptotic}.  Part (i) requires
exchangeability only, whereas part (ii) requires i.i.d.\ scores.

\subsection{Derivation of the Efficient Influence Function}
\label{sec:eif-derivation}

\begin{Pro}\label{pro:eif}
Assume Condition~\ref{cond:regularity} at $P$. Consider the paths with
$\dif P_t/\dif P=1+t\ell$, where $\ell$ is bounded, $P\ell=0$, and
$|t|$ is sufficiently small. Let $\epsilon_t$ be the $q$-quantile of
$\|\Y-\rmE_{P_t}(\Y\mid\X)\|$ under $P_t$. Then
$\left.\dif\epsilon_t/\dif t\right|_{t=0}=P(\phi\ell)$
for every such path. Their scores have closed linear span $L_2^0(P)$,
and their canonical gradient is $\phi(Z)$ in \eqref{eq:app-eif}.
\end{Pro}

\begin{proof}
We use the pathwise-derivative approach \citep[Chapter~25]{van2000asymptotic}.
Take $|t|\|\ell\|_\infty\le1/2$. The tilted law has a finite second
moment since $\dif P_t/\dif P\le 3/2$, so its conditional mean and
radius are defined even if the tilted density loses smoothness.
Write $\rmE_t$ and $\Pr_t$ for expectation and probability under $P_t$,
and $\f_t(\x)=\rmE_t(\Y\mid\X=\x)$. We show that
\begin{equation}\label{eq:pathwise}
\left.\frac{\partial\epsilon_t}{\partial t}\right|_{t=0}
=\rmE\{\phi(Z)\ell(Z)\}.
\end{equation}

\emph{Step 1: derivative of the conditional mean.}
Changing measure in the conditional expectation gives
\[
\f_t(\x)=\frac{\rmE[\Y\{1+t\ell(Z)\}\mid\X=\x]}
{\rmE[1+t\ell(Z)\mid\X=\x]}
=\f(\x)+\frac{t\,\ba(\x)}{1+t\,b(\x)},
\]
where
\[
\ba(\x)=\rmE\{\bU\ell(Z)\mid\X=\x\},\qquad
b(\x)=\rmE\{\ell(Z)\mid\X=\x\}.
\]
Hence
\begin{equation}\label{eq:fdot}
\left.\frac{\partial\f_t(\x)}{\partial t}\right|_{t=0}
=\ba(\x)=\rmE[\{\Y-\f(\x)\}\ell(Z)\mid\X=\x].
\end{equation}
Moreover, $\bh_t\equiv\f_t-\f$ satisfies
$\|\bh_t(\x)-t\,\ba(\x)\|\le2t^2\sup|\ell|\,\|\ba(\x)\|$ and
$\rmE\|\ba(\X)\|^2\le(\sup|\ell|)^2\rmE\|\bU\|^2<\infty$.

\emph{Step 2: expansion of the quantile equation.}
Let $\Phi(t,e)=\Pr_t\{\|\Y-\f_t(\X)\|\le e\}$.  Since
$\Y-\f_t(\X)=\bU-\bh_t(\X)$,
\[
\Phi(t,e)=\rmE\left[G\{\X,\bh_t(\X),e\}\right]
+t\,\rmE\left[\ell(Z)I\{\|\bU-\bh_t(\X)\|\le e\}\right],
\]
with $G$ defined in Lemma~\ref{lem:shift}.  By \eqref{eq:taylor},
Step~1 and the uniform boundary bound in Lemma~\ref{lem:shift},
uniformly in $e\in\calN$,
\[
\rmE\left[G\{\X,\bh_t(\X),e\}\right]
=F_R(e)+t\,e^{-1}\rmE\{\bkappa_e(\X)\trans\ba(\X)\}+O(t^2).
\]
For the second term, the triangle inequality shows that
$I\{\|\bU-\bh_t(\X)\|\le e\}$ and $I\{R\le e\}$ can differ only when
$|R-e|\le\|\bh_t(\X)\|$, and
\[
\Pr\{|R-e|\le\|\bh_t(\X)\|\}
\le\Pr\{|R-e|\le|t|^{1/2}\}+\Pr\{\|\bh_t(\X)\|>|t|^{1/2}\}
\longrightarrow0
\]
as $t\to0$, uniformly for $e$ in a neighbourhood of $\epsilon_R$, because
$f_R$ is bounded on $\calN$ and $\rmE\|\bh_t(\X)\|^2=O(t^2)$.  Therefore,
uniformly for $e$ in a neighbourhood of $\epsilon_R$,
\begin{equation}\label{eq:Phi-expansion}
\Phi(t,e)=F_R(e)+t\,c(e)+o(t),
\qquad
c(e)=\rmE[\ell(Z)I\{R\le e\}]
+e^{-1}\rmE\{\bkappa_e(\X)\trans\ba(\X)\}.
\end{equation}
By the definition of $\ba$, iterated expectations and
$\rmE\{\ell(Z)\}=0$,
\begin{equation}\label{eq:c-function}
c(e)=\rmE\left(\ell(Z)\left[I\{R\le e\}-q
+e^{-1}\bkappa_e(\X)\trans\bU\right]\right)
=\rmE\{\ell(Z)\psi(Z,e)\}.
\end{equation}

\emph{Step 3: derivative of the quantile.}
Under $P_t$, $\Y$ still has a conditional density given $\X$, so
$\Phi(t,\epsilon_t)=q$.  For any small $r>0$,
\eqref{eq:Phi-expansion} gives
$\Phi(t,\epsilon_R\pm r)\to F_R(\epsilon_R\pm r)$, and
$F_R(\epsilon_R-r)<q<F_R(\epsilon_R+r)$; because $\Phi(t,\cdot)$ is
nondecreasing, $\epsilon_t\to\epsilon_R$ as $t\to0$.  Evaluating
\eqref{eq:Phi-expansion} at $e=\epsilon_t$ and using the
differentiability of $F_R$ at $\epsilon_R$,
\[
0=\Phi(t,\epsilon_t)-q
=f_R(\epsilon_R)(\epsilon_t-\epsilon_R)\{1+o(1)\}+t\,c(\epsilon_t)+o(t).
\]
The indicator term in $c(e)$ is continuous at $\epsilon_R$ because $R$
has no atom there. The boundary term is continuous by
Lemma~\ref{lem:shift} and $\rmE\|\ba(\X)\|<\infty$. Hence
\[
\left.\frac{\partial\epsilon_t}{\partial t}\right|_{t=0}
=-\frac{c(\epsilon_R)}{f_R(\epsilon_R)}
=\rmE\left\{-\frac{\psi(Z,\epsilon_R)}{f_R(\epsilon_R)}\,
\ell(Z)\right\},
\]
which is \eqref{eq:pathwise}.

\emph{Step 4: canonical gradient for the stated paths.}
The function $\phi(Z)$ has mean zero, because
$F_R(\epsilon_R)=q$ and $\rmE(\bU\mid\X)=\mathbf 0$, and its variance is
finite by Lemma~\ref{lem:shift} and Condition~\ref{cond:regularity}(i).
The scores of the stated paths are all bounded mean-zero functions.
Truncation and centering show that these scores are dense in $L_2^0(P)$.
Consequently \eqref{eq:pathwise} uniquely determines $\phi$ in that
space as the canonical gradient for these paths.
\end{proof}

\subsection{Asymptotic Normality of SMCP}
\label{sec:smcp-proof}

Let $\bbP_n$ be the empirical measure of the $n$ calibration observations,
$\bbG_n=\sqrt n(\bbP_n-P)$, and $\wh F_S(e)=\bbP_n I\{S\le e\}$. Write
$\wh F_S^{-1}(u)=\inf\{s:\wh F_S(s)\ge u\}$ for the empirical quantile.
Algorithm~\ref{alg:smcp} starts at $\wh e_0=\wh\epsilon_{\rm MCP}$ and uses
\begin{equation}\label{eq:smcp-update}
 \wh e_k=\wh F_S^{-1}\!\left(q-\bbP_n\psi_1(\cdot,\wh e_{k-1})\right),
 \qquad \wh\epsilon_{\rm SMCP}=\wh e_K .
\end{equation}
Here $K$ is the first $k\ge1$ with $|\wh e_k-\wh e_{k-1}|<\delta$, or
$K_{\max}$ if the threshold is never reached. For SMCP-fixed and
SMCP-adaptive, $\wh\bkappa_e$ denotes the fitted boundary moment using all
$n$ calibration observations, the uniform kernel $K_h$ and bandwidth
$h=1.06\,a\,\wh\sigma n^{-1/5}$ of the main text. In SMCP-adaptive the bootstrap selects the
bandwidth factor before the final iteration \eqref{eq:smcp-update}.

Write $\mathbf w_e=\bkappa_e/e$, $\wh{\mathbf w}_e=\wh\bkappa_e/e$, and
$\bh=\wh\f-\f$. Thus $\psi_1(Z,e)=\wh{\mathbf w}_e(\X)\trans
\{\bU-\bh(\X)\}$. Put $r_n=n^{-1/4}$ and
$J_n=[\epsilon_R-r_n,\epsilon_R+r_n]$, which is contained in $\calN$ for
large $n$. When $P$ acts on a fitted function it integrates over a fresh
observation with the fits held fixed.

\begin{condition}\label{cond:nuisance}
The external pipeline and the fitted boundary moment satisfy
\[
 \|\bh\|_{P,2}^2+
 \|\bh\|_{P,2}\sup_{t\in J_n}
       \|\wh{\mathbf w}_t-\mathbf w_t\|_{P,2}=o_p(n^{-1/2}).
\]
\end{condition}

\begin{condition}\label{cond:process}
For the correction fitted on the full calibration sample,
\[
 \sup_{t\in J_n}\left|\bbG_n\!\left\{\psi_1(\cdot,t)
       -\mathbf w_{\epsilon_R}(\X)\trans\bU\right\}\right|=o_p(1).
\]
\end{condition}

Condition~\ref{cond:nuisance} controls the bias from estimating the center
and the boundary moment. Condition~\ref{cond:process} controls the effect
of using the same observations to fit and evaluate the correction. Both
conditions are verified below for the pooled kernel estimator in the main text.

\begin{Th}\label{th:smcp}
Under Conditions~\ref{cond:regularity}--\ref{cond:process}, the radius
returned by Algorithm~\ref{alg:smcp} after any finite number $K\ge1$ of updates,
possibly chosen by the stopping rule, satisfies
\[
 \sqrt n(\wh\epsilon_{\rm SMCP}-\epsilon_R)
 =\frac{1}{\sqrt n}\sum_{i=1}^n\phi(Z_i)+o_p(1)
 \convd \mathrm N\!\left(0,\rmE\{\phi(Z)^2\}\right).
\]
The returned value is an approximate root with
$\bbP_n\widehat\psi(\cdot,\wh\epsilon_{\rm SMCP})=o_p(n^{-1/2})$.
The prediction set for an independent new scan has conditional coverage
$F_S(\wh\epsilon_{\rm SMCP})\convp q$ given the calibration data, the
fitted pipeline and any bandwidth-selection randomness.
\end{Th}

\begin{proof}
Write $\epsilon=\epsilon_R$. The update uses the indicator at a candidate
radius $s$ and the correction at the preceding radius $t$. We first show
that, uniformly for $s,t\in J_n$,
\begin{equation}\label{eq:frozen-score}
 \wh F_S(s)-q+\bbP_n\psi_1(\cdot,t)
 =F_R(s)-q+\bbP_n\psi(\cdot,\epsilon)+o_p(n^{-1/2}).
\end{equation}

\emph{Population terms.}
Since $S=\|\bU-\bh(\X)\|$, Lemma~\ref{lem:shift} gives, uniformly on
$\calN$,
\begin{equation}\label{eq:FS-FR}
 F_S(s)-F_R(s)=P\{\mathbf w_s(\X)\trans\bh(\X)\}
                 +O(\|\bh\|_{P,2}^2).
\end{equation}
Also $P\psi_1(\cdot,t)=-P\{\wh{\mathbf w}_t(\X)\trans\bh(\X)\}$ by
$\rmE(\bU\mid\X)=0$. The uncancelled linear term is therefore
$P\{(\mathbf w_s-\wh{\mathbf w}_t)\trans\bh\}$. By the Lipschitz bound in
Lemma~\ref{lem:shift}, its absolute value on $J_n$ is at most
\[
 \|\bh\|_{P,2}
 \left(2L_1r_n+\sup_{t\in J_n}\|\wh{\mathbf w}_t-\mathbf w_t\|_{P,2}\right)
 =o_p(n^{-1/2}),
\]
since Condition~\ref{cond:nuisance} implies $\|\bh\|_{P,2}=o_p(r_n)$.
This proves the population part of \eqref{eq:frozen-score}.

\emph{Empirical fluctuations.}
At $s=\epsilon$, the indicators $I\{S\le\epsilon\}$ and
$I\{R\le\epsilon\}$ can differ only if $|R-\epsilon|\le\|\bh(\X)\|$.
The probability of this event tends to zero because $\|\bh\|_{P,2}=o_p(1)$
and $F_R$ is continuous at $\epsilon$. Conditional on the external fit,
the centered empirical difference thus has variance $o_p(1)$ on the
$\bbG_n$ scale. For $s\in J_n$ the remaining fluctuation is an increment
of the empirical CDF of $S$. By \eqref{eq:FS-FR},
$F_S(\epsilon+r_n)-F_S(\epsilon-r_n)=o_p(1)$. Conditional on the external
fit the scores are i.i.d.\ with continuous CDF $F_S$, so their centered
empirical CDF has the law of the uniform empirical process evaluated at
$F_S(s)$. Stochastic equicontinuity of that process
\citep[Chapter~19]{van2000asymptotic} gives
\[
 \sup_{s\in J_n}
 \left|\bbG_n\{I(S\le s)-I(R\le\epsilon)\}\right|=o_p(1).
\]
Combining this bound with Condition~\ref{cond:process} and the population
calculation proves \eqref{eq:frozen-score}, since $P\psi(\cdot,\epsilon)=0$.

\emph{Initialization and stopping.}
At each endpoint $\epsilon\pm r_n$, the conditional binomial variance
gives $\wh F_S-F_S=O_p(n^{-1/2})$. By \eqref{eq:FS-FR} and
the uniform bound on $\mathbf w_s$ in Lemma~\ref{lem:shift},
$F_S-F_R=o_p(r_n)$ uniformly on
$\calN$. Since $F_R(\epsilon\pm r_n)=q\pm f_R(\epsilon)r_n+o(r_n)$ and
$k_n/n=q+O(n^{-1})$, the MCP initial value lies in $J_n$ with probability
tending to one.

For any preceding radius $t\in J_n$, denote the update in
\eqref{eq:smcp-update} by $s(t)$. The term $\bbP_n\psi(\cdot,\epsilon)$
is $O_p(n^{-1/2})$ by its finite variance. Hence \eqref{eq:frozen-score}
has opposite signs at the two endpoints of $J_n$, negative at the left
and positive at the right, simultaneously for all $t\in J_n$ with
probability tending to one. The adjusted quantile level is then in $(0,1)$
and $s(t)\in J_n$. The scores are almost surely distinct, so the empirical
CDF overshoots that level by at most $1/n$. Substituting $s=s(t)$ into
\eqref{eq:frozen-score} yields, uniformly in $t\in J_n$,
\[
 F_R\{s(t)\}-q=-\bbP_n\psi(\cdot,\epsilon)+o_p(n^{-1/2}).
\]
The positive lower bound on $f_R$ first gives
$\sup_{t\in J_n}|s(t)-\epsilon|=O_p(n^{-1/2})$. Taylor expansion at
$\epsilon$ then gives, uniformly for the same updates,
\[
 s(t)-\epsilon
 =-\frac{\bbP_n\psi(\cdot,\epsilon)}{f_R(\epsilon)}+o_p(n^{-1/2}).
\]
Starting at $\wh e_0\in J_n$, every iteration stays in $J_n$ and every
update from the first one satisfies this expansion on the same event.
It therefore holds at the index $K$ selected by the stopping rule.
Taking $s=t=\wh e_K$ in \eqref{eq:frozen-score} gives the stated
estimating-equation residual. Equation~\eqref{eq:app-eif} and the i.i.d.\ central limit theorem give the
claimed limit. Finally, independence of the new scan gives conditional
coverage $F_S(\wh\epsilon_{\rm SMCP})$, which converges to $F_R(\epsilon)=q$
by \eqref{eq:FS-FR} and consistency of the returned radius.
\end{proof}

\par\medskip\noindent\textit{Verification for the pooled boundary estimator.}
Suppose $\mathbf w_{\epsilon_R}(\X)=\ba$ almost surely for some vector
$\ba$, and write $H_n=\|\bh\|_{P,2}=o_p(1)$. Under Condition~\ref{cond:regularity},
Lemma~\ref{lem:shift} gives $\sup_{t\in J_n}\|\mathbf w_t-\ba\|_{P,2}\le L_1r_n$.
For either bandwidth rule in the main text, suppose that the bandwidth factor
lies in a fixed compact subinterval of $(0,\infty)$. For the pooled vector
$\wh{\mathbf w}_t=\wh\bkappa_t/t$, we have
\begin{equation}\label{eq:pooled-error}
 D_n:=\sup_{t\in J_n}\|\wh{\mathbf w}_t-\ba\|
 =O_p(r_n+n^{-3/10}+n^{-1/5}+H_n)=o_p(1).
\end{equation}
To see this, put $\mathbf V=\bU-\bh(\X)$, so $S=\|\mathbf V\|$. Conditional
on the external fit, $\bbP_n\|\bh(\X)\|^2=o_p(1)$ by Markov's inequality.
Since $|S-R|\le\|\bh(\X)\|$, the sample standard deviation of $S$ converges
to $\mathrm{sd}(R)\in(0,\infty)$. Thus the selected bandwidth $b$ lies
between constant multiples of $n^{-1/5}$ with probability tending to one.
For endpoints $l,u\in\calN$, each coordinate of
$\mathbf V I\{l<S\le u\}$ belongs to a uniformly bounded VC-subgraph
class indexed by intervals. Its supremum of centered empirical means
is $O_p(n^{-1/2})$ conditional on the external fit
\citep[Chapter~19]{van2000asymptotic}. Dividing by $2b$ gives the term
$O_p(n^{-3/10})$, uniformly over the candidate bandwidths and $t\in J_n$.

By polar coordinates the corresponding population kernel mean at fixed
$t,b$ is the average over $[t-b,t+b]$ of
\[
 \mathbf g_{\bh}(s)
 =s^d\rmE\int_{\partial B_1}\bv\,
       p\{s\bv+\bh(\X)\mid\X\}\,\sigma_1(\dif\bv).
\]
The Lipschitz density bound gives
$\sup_{s\in\calN}\|\mathbf g_{\bh}(s)-\mathbf g_{\mathbf 0}(s)\|
\le C H_n$. The oracle moment $\mathbf g_{\mathbf 0}(s)=\rmE\bkappa_s(\X)$
is Lipschitz on $\calN$ by Lemma~\ref{lem:shift}, so its symmetric
kernel average differs from $\mathbf g_{\mathbf 0}(t)$ by $O(b)$.
Dividing by $t$ and using
$\|\rmE\mathbf w_t(\X)-\ba\|\le L_1r_n$ proves \eqref{eq:pooled-error}.
If $\mathbf g_{\mathbf 0}$ has a Lipschitz derivative near $\epsilon_R$,
the linear term integrates to zero and $O(b^2)$ replaces $O(b)$.

For the pooled fit,
\[
 \sup_{t\in J_n}\left|\bbG_n\{\psi_1(\cdot,t)-\ba\trans\bU\}\right|
 \le D_n\|\bbG_n\bU\|+(\|\ba\|+D_n)\|\bbG_n\bh(\X)\|.
\]
The first empirical process is $O_p(1)$ by the finite second moment of
$\bU$, and the second is $o_p(1)$ by its conditional variance bound
$H_n^2$. This proves Condition~\ref{cond:process} without separating the
observations used to estimate and evaluate $\wh{\mathbf w}_t$.
For Condition~\ref{cond:nuisance} the left-hand side is at most
$H_n^2+H_n(D_n+L_1r_n)$. With the $O(b)$ kernel bias,
$H_n=o_p(n^{-3/10})$ suffices. With the $O(b^2)$ bias,
$H_n=o_p(n^{-1/4})$ suffices.
If $\mathbf w_{\epsilon_R}(\X)$ varies with $\X$, pooling estimates its
marginal mean at the target radius, and this verification no longer applies.

\par\medskip\noindent\textit{Variance of the radius.}
The variance in Theorem~\ref{th:smcp} is
$\rmE\{\psi(Z,\epsilon_R)^2\}/f_R(\epsilon_R)^2$, where
\begin{equation}\label{eq:psi-variance}
 \rmE\{\psi(Z,\epsilon_R)^2\}
 =\alpha(1-\alpha)
 +2\rmE[I\{R\le\epsilon_R\}\mathbf w_{\epsilon_R}(\X)\trans\bU]
 +\rmE[\{\mathbf w_{\epsilon_R}(\X)\trans\bU\}^2].
\end{equation}
When $\wh\f=\f$, MCP and SMCP estimate the same radius. SMCP then has
smaller asymptotic variance exactly when the last two terms have a
negative sum. Conditional symmetry of $\bU$ about zero gives
$\bkappa_{\epsilon_R}=\mathbf 0$ and equal asymptotic variances.
If two pipelines satisfy Theorem~\ref{th:smcp} for the same law of
$(\X,\Y)$ and use the same calibration observations, their SMCP radii
have the same first-order expansion. Their difference is therefore
$o_p(n^{-1/2})$.

\subsection{Proof of Theorem~\ref{th:teststat}}
\label{sec:proof-th1}

Theorem~\ref{th:teststat} concerns the statistic
$T_j=V_j^{-1/2}W_{n,m,j}$, $j\in\{{\rm MCP},{\rm SMCP}\}$, where
\[
W_{n,m,j}=m^{-1/2}\sum_{i=1}^m
\left[I\{S(\X_{n+i},\Y_{n+i})\le\wh\epsilon_j\}-q\right].
\]
The indicators are computed from the score $S$, whose $q$-quantile is
$\epsilon_S$, whereas $\wh\epsilon_{\rm SMCP}$ estimates $\epsilon_R$.
For the root-$m$ centering of the coverage test, we impose the following
additional alignment condition.

\begin{condition}\label{cond:alignment}
As $n,m\to\infty$, $\sqrt m\{F_S(\epsilon_R)-q\}=o_p(1)$.
\end{condition}

By \eqref{eq:FS-FR}, Condition~\ref{cond:nuisance} and $m/n=O(1)$,
Condition~\ref{cond:alignment} holds if
\bsq
\sqrt m\,P\{\mathbf w_{\epsilon_R}(\X)\trans\bh(\X)\}=o_p(1).
\esq
If $\wh\f=\f$, then $F_S(\epsilon_R)=q$ for every $n$.
Theorem~\ref{th:smcp} only uses Conditions~\ref{cond:regularity}--\ref{cond:process}
to estimate $\epsilon_R$ and establish limiting coverage.

\begin{proof}
Let $\calF_n$ be generated by the calibration sample, the external fit and
any bandwidth-selection randomness independent of the new scans. Set
$p_{n,j}=F_S(\wh\epsilon_j)$, the conditional coverage given $\calF_n$,
and $\tau_{\rm MCP}^2=q(1-q)$,
$\tau_{\rm SMCP}^2=P\{\psi(\cdot,\epsilon_R)^2\}$.
We first show that
\begin{equation}\label{eq:B-limit}
 B_{n,m,j}=\sqrt m(p_{n,j}-q)\convd\mathrm N(0,c\,\tau_j^2),
\end{equation}
where the limit is zero if $c=0$.

For MCP, $F_S(S_i)$ are i.i.d.\ uniform variables by continuity.
For all sufficiently large $n$, $k_n=\lceil(n+1)q\rceil\le n$ and
$p_{n,{\rm MCP}}$ is their $k_n$th order statistic, with
$\mathrm{Beta}(k_n,n+1-k_n)$ distribution. For fixed $x$, the probability
that $\sqrt n(p_{n,{\rm MCP}}-q)\le x$ equals the probability that a
$\mathrm{Binomial}(n,q+x/\sqrt n)$ variable is at least $k_n$.
Since $k_n=nq+O(1)$, the binomial central limit theorem gives
$\sqrt n(p_{n,{\rm MCP}}-q)\convd\mathrm N(0,q(1-q))$, proving
\eqref{eq:B-limit}.

For SMCP, write $\wh e=\wh\epsilon_{\rm SMCP}$ and $\epsilon=\epsilon_R$.
By Theorem~\ref{th:smcp}, $\wh e-\epsilon=O_p(n^{-1/2})$.
Subtracting \eqref{eq:FS-FR} at $\wh e$ and $\epsilon$ and using
Lemma~\ref{lem:shift} gives
\[
 |(F_S-F_R)(\wh e)-(F_S-F_R)(\epsilon)|
 \ \le\ L_1|\wh e-\epsilon|\,\|\bh\|_{P,2}+O_p(\|\bh\|_{P,2}^2)
 =o_p(n^{-1/2})
\]
on $\{\wh e\in\calN\}$, whose probability tends to one. The last bound
uses Condition~\ref{cond:nuisance}. Expanding $F_R$ at $\epsilon$ and
using Condition~\ref{cond:alignment}, Theorem~\ref{th:smcp} and
\eqref{eq:app-eif} yields
\[
 \sqrt m(p_{n,{\rm SMCP}}-q)
 =\sqrt m\,f_R(\epsilon)(\wh e-\epsilon)+o_p(1)
 =-\sqrt{m/n}\,\frac1{\sqrt n}\sum_{i=1}^n\psi(Z_i,\epsilon)+o_p(1).
\]
The i.i.d.\ central limit theorem gives \eqref{eq:B-limit}.

Conditionally on $\calF_n$, the new coverage count is
$\mathrm{Binomial}(m,p_{n,j})$. Write $A_{n,m,j}=W_{n,m,j}-B_{n,m,j}$.
Since $p_{n,j}\convp q$, the conditional characteristic function of
$A_{n,m,j}$, for fixed real $t$, satisfies
\[
 \rmE\{\exp(it A_{n,m,j})\mid\calF_n\}
 =\left[e^{-itp_{n,j}/\sqrt m}
 (1-p_{n,j}+p_{n,j}e^{it/\sqrt m})\right]^m
 \convp e^{-t^2q(1-q)/2}.
\]
This follows by a second-order Taylor expansion, uniform in $p_{n,j}\in[0,1]$.
The characteristic functions are bounded by one, so convergence also
holds in $L_1$. Multiplying by $\exp(itB_{n,m,j})$, which is
$\calF_n$-measurable, and taking expectations therefore gives
$W_{n,m,j}\convd\mathrm N(0,q(1-q)+c\,\tau_j^2)$ by \eqref{eq:B-limit}.
Both limiting variances are positive.

Since $V_j>0$ for both methods, $T_j=W_{n,m,j}/\sqrt{V_j}\convd N(0,1)$.
\end{proof}

\end{document}